\documentclass[journal]{IEEEtran}
\usepackage{amsmath,amssymb,amsfonts}
\usepackage{graphicx}
\usepackage{cite}
\usepackage{algorithm}
\usepackage{algpseudocode}
\usepackage{booktabs}
\usepackage{multirow}
\usepackage{array}
\usepackage{xcolor}
\usepackage{tikz}
\usetikzlibrary{arrows.meta,positioning,decorations.pathreplacing,calc,shapes.symbols,fit}
\usepackage[hidelinks]{hyperref}

\newtheorem{theorem}{Theorem}
\newtheorem{proposition}{Proposition}
\newtheorem{lemma}{Lemma}
\newtheorem{corollary}{Corollary}
\newtheorem{remark}{Remark}

\newcommand{\kr}{\diamond}
\newcommand{\had}{\circledast}
\newcommand{\T}{\mathsf{T}}
\renewcommand{\H}{\mathsf{H}}
\newcommand{\bH}{\mathbf{H}}
\newcommand{\bHb}{\bar{\mathbf{H}}}
\newcommand{\bX}{\mathbf{X}}
\newcommand{\bY}{\mathbf{Y}}
\newcommand{\bN}{\mathbf{N}}
\newcommand{\bP}{\mathbf{P}}
\newcommand{\bD}{\mathbf{D}}
\newcommand{\bC}{\mathbf{C}}
\newcommand{\bS}{\mathbf{S}}
\newcommand{\bF}{\mathbf{F}}
\newcommand{\bR}{\mathbf{R}}
\newcommand{\bE}{\mathbf{E}}
\newcommand{\bW}{\mathbf{W}}
\newcommand{\bI}{\mathbf{I}}
\newcommand{\bU}{\mathbf{U}}
\newcommand{\bG}{\mathbf{G}}
\newcommand{\Ar}{\mathbf{A}_r}
\newcommand{\Br}{\mathbf{B}_r}
\newcommand{\bone}{\mathbf{1}}
\newcommand{\bPhi}{\boldsymbol{\Phi}}
\newcommand{\bOmega}{\boldsymbol{\Omega}}
\newcommand{\bDelta}{\boldsymbol{\Delta}}
\newcommand{\bGamma}{\boldsymbol{\Gamma}}
\newcommand{\bdelta}{\boldsymbol{\delta}}
\newcommand{\bgamma}{\boldsymbol{\gamma}}
\newcommand{\cY}{\mathcal{Y}}
\newcommand{\cN}{\mathcal{N}}
\newcommand{\cA}{\mathcal{A}}
\newcommand{\cL}{\mathcal{L}}
\newcommand{\cS}{\mathcal{S}}
\newcommand{\CC}{\mathbb{C}}
\newcommand{\rank}{\operatorname{rank}}
\newcommand{\vect}{\operatorname{vec}}
\newcommand{\diag}{\operatorname{diag}}
\newcommand{\tr}{\operatorname{tr}}
\newcommand{\rng}{\operatorname{range}}

\newcommand{\rev}[1]{\textcolor{black}{#1}} 
\definecolor{revtens}{RGB}{0,0,0} 
\newcommand{\revT}[1]{#1}       
\makeatletter 
\g@addto@macro\@floatboxreset{\normalcolor}
\renewcommand\fs@ruled{\def\@fs@cfont{\bfseries}\let\@fs@capt\floatc@ruled
  \def\@fs@pre{{\normalcolor\hrule height.8\p@ depth\z@}\kern2\p@}%
  \def\@fs@post{\kern2\p@{\normalcolor\hrule}\relax}%
  \def\@fs@mid{\kern2\p@{\normalcolor\hrule}\kern2\p@}%
  \let\@fs@iftopcapt\iftrue}
\renewcommand\floatc@ruled[2]{{\normalcolor{\@fs@cfont #1} #2\par}}
\makeatother
\newenvironment{revTblock}{\par\leavevmode\color{revtens}\ignorespaces}{\par}
\newcommand{\cP}{\mathcal{P}}
\newcommand{\cZ}{\mathcal{Z}}
\newcommand{\cE}{\mathcal{E}}
\newcommand{\cG}{\mathcal{G}}
\newcommand{\cI}{\mathcal{I}}
\newcommand{\cT}{\mathcal{T}}

\makeatletter
\g@addto@macro\normalsize{\setlength\abovedisplayskip{4pt plus 2pt minus 2pt}\setlength\belowdisplayskip{4pt plus 2pt minus 2pt}%
  \setlength\abovedisplayshortskip{1pt plus 1pt}\setlength\belowdisplayshortskip{2pt plus 1pt minus 1pt}\setlength\jot{2pt}}
\makeatother
\begin{document}


\title{Semi-Blind Channel and Symbol Estimation for Space-Time Stacked Intelligent Metasurface}

\author{Andr\'e~L.~F.~de~Almeida and Donatella Darsena
\thanks{This work is partially supported by the National Institute of
Science and Technology (INCT-Signals) sponsored by Brazil's National
Council for Scientific and Technological Development (CNPq) (Proc.\
406517/2022-3), and FUNCAP (Proc.\ INCT-25255-82587.32.41/64). A.~L.~F.~de~Almeida is with the Laboratory of Applied Signal Processing (LASP) and the Wireless Telecom Research Group (GTEL), Department of Teleinformatics Engineering, Federal University of Cear\'a, Fortaleza, Brazil (e-mail: andre@gtel.ufc.br). \rev{Donatella Darsena is with the Department of Electrical Engineering and Information Technology (DIETI), University Federico II, Naples, Italy (e-mail: donatella.darsena@unina.it)}.}}


\maketitle

\begin{abstract}
Stacked intelligent metasurfaces (SIMs) perform high-dimensional linear transformations in the wave domain with only a few radio-frequency (RF) chains. For the same reason, the channel beyond the last layer is invisible to a single SIM configuration, and supervised training costs at least as many pilot periods as there are radiating meta-atoms. Space--time SIMs (ST-SIMs) add a fast, slot-wise reconfigurable input layer to a slowly reconfigured stack. We show that this temporal degree of freedom, driven by pseudo-random phase profiles known at the receiver, implements a wave-domain Khatri--Rao space--time code and turns channel acquisition into a structured tensor problem where the payload helps identify the channel. Since the fast layer is narrower than the radiating aperture, the resulting third-order constrained PARAFAC model reveals only a projection of the channel. Switching one internal layer on a slower timescale removes this limitation, yielding a fourth-order nested PARAFAC model. \rev{The recovered physical channel supports both space--time and conventional space-only SIM operation, the latter using temporal reconfiguration only for acquisition.} We characterize the rank of the sounding operator, prove a necessary and sufficient condition for semi-blind identifiability up to a complex scalar that a single pilot symbol removes, and derive a structured alternating least-squares receiver with an exact finite-alphabet stage, together with the semi-blind Cram\'er--Rao bound and an optimized code design. Simulations with a Rayleigh--Sommerfeld SIM model show that a single pilot vector per slot suffices to reach the known-data bound and that the receiver outperforms pilot-only and conventional SIM training with fewer pilots.
\end{abstract}


\renewcommand\baselinestretch{.895}

\section{Introduction}
\IEEEPARstart{L}{arge} electromagnetic apertures underpin the spatial resolution, array gain, and multiplexing capability envisioned for sixth-generation (6G) wireless systems, but fully digital large arrays, with one RF chain per antenna, become prohibitively expensive and power-hungry as the aperture grows. Programmable metasurfaces move part of the signal transformation into the wave domain~\cite{DiRenzo2020,An2026Emerging}. Whereas a reconfigurable intelligent surface (RIS) shapes the propagation environment, a stacked intelligent metasurface (SIM) is integrated with the transceiver and acts as a multilayer analog processor, in the spirit of diffractive deep neural networks~\cite{An2023SIM}.

A SIM cascades transmissive metasurface layers separated by short free-space regions: each layer applies a diagonal phase (and possibly amplitude) response, and diffraction between layers mixes the field spatially~\cite{An2023SIM,Darsena2025AP}. Dimensional-adaptation layers (DALs), in which only a subset of meta-atoms transmit and the rest absorb, decouple the input and output aperture sizes from those of the intermediate layers~\cite{Darsena2026STSIM}. Since the first holographic multiple-input multiple-output (MIMO) design~\cite{An2023SIM}, SIM research has advanced quickly~\cite{An2026Survey}. SIMs have been applied to multiuser beamforming, precoding, and transceiver design~\cite{An2025MUBF,Darsena2025AP,Wang2026IFP}, to cell-free, near-field, OFDM, and energy-efficient systems~\cite{Li2024CellFree,Li2025NF,Li2026OFDM,Shi2026EE}, to direction-of-arrival estimation and sensing~\cite{An2024DOA,Niu2024ISAC}, and to physically consistent multiport modeling~\cite{Nerini2024}. Most of these designs assume perfect channel state information (CSI), yet the low RF-chain count that makes SIMs attractive also makes channel acquisition hard. With $N_t$ RF chains and $V\gg N_t$ radiating meta-atoms, a fixed SIM configuration reveals only an $N_t$-dimensional projection of the $V$-dimensional channel beyond the stack, whereas wave-domain beamforming and SIM synthesis require the full physical channel~\cite{An2023SIM,Darsena2025AP,Darsena2026STSIM}. Supervised training therefore needs at least $V$ pilot periods per coherence interval~\cite[Remark~2]{Darsena2026STSIM}.

Existing SIM estimators collect pilots over several SIM configurations and exploit the correlation induced by the stack~\cite{Yao2024SIMCE}, combine digital and wave-domain processing~\cite{Nadeem2024}, or resort to coded beam training, which returns beam indices rather than full CSI~\cite{Zhang2026BT}; deep-unfolding SIM detectors rely on data-driven training~\cite{Chen2026DU}. For RIS, whose channel estimation is reviewed in~\cite{Swindlehurst2022}, tensor methods~\cite{Kolda2009,Sidiropoulos2017} have proved particularly effective, because each controllable surface adds a mode to the received signal. PARAFAC-based estimators~\cite{Wei2021,Araujo2021} and semi-blind receivers that jointly estimate the cascaded channel and the data~\cite{Araujo2022SB,Araujo2023TSP} follow the line of blind and semi-blind PARAFAC receivers for wireless communications~\cite{Sidiropoulos2000,Sidiropoulos2002KRST,Favier2014TSTF}. For SIMs, a nested tensor estimator was proposed in~\cite{Ginige2025}, and TenSIM~\cite{deAlmeida2026TenSIM} varies central layers during pilot-only training to obtain PARAFAC and Tucker models. All these SIM estimators are \emph{supervised}: their pilot overhead grows with the aperture, the payload does not contribute to estimation, and every training configuration requires reprogramming layers of the stack. Semi-blind tensor receivers, which remove these limitations for RIS, have not been developed for SIMs, and neither has the temporal degree of freedom offered by space--time SIMs.

\subsection{Space--Time SIMs}\label{subsec:stsim}
Conventional SIMs are \emph{space-only} (S-only): all layers are reprogrammed once per coherence interval of duration $T$. A space–time SIM (ST-SIM) architecture was recently proposed in~\cite{Darsena2026STSIM}, which splits the stack into two blocks with different reconfiguration rates (Fig.~\ref{fig:system}): an \emph{ST block}, formed by the input DAL (ST-DAL) only, whose phase-controlled meta-atoms are reprogrammed once per slot of duration $T_s=T/M$, i.e., $M$ times per coherence interval, and an \emph{S-only block}, formed by the remaining layers and reprogrammed once per coherence interval. The ST-DAL is thus a \emph{time-varying} diagonal operator in front of a \emph{fixed} multilayer transformation, so the end-to-end response changes from slot to slot even though the channel does not. \rev{The ST-DAL is reconfigured at the slot rate $1/T_s$, which is much lower than the symbol rate $1/T_b$, with each configuration maintained over several symbol periods. We further assume that switching transients and memory effects are negligible within the useful symbol intervals (known as the \emph{adiabatic approximation}). Slot-rate reconfiguration thus differs from the operation of space--time-coding metasurfaces~\cite{Zhang2018STC}, which are modulated at symbol or sub-symbol rates to synthesize harmonics on purpose. The distinction among the adiabatic approximation, the frequency selectivity of the meta-atoms, and the frequency conversion induced by temporal modulation is discussed in detail in~\cite{Darsena2026DualMode}.}
In~\cite{Darsena2026STSIM}, the ST-DAL draws i.i.d.\ random phases to create artificial channel fluctuations for opportunistic scheduling and multiuser diversity under slow fading and partial CSI at the transmitter.

The space--time architecture thus adds a \emph{temporal} degree of freedom \emph{within} the coherence interval, at the cost of fast control of a single, narrow layer ($Z\le Q$ meta-atoms), while the demanding synthesis of the S-only block (e.g., by projected gradient~\cite{Darsena2025AP,Darsena2026STSIM} or layer-by-layer optimization~\cite{An2025MUBF,Shi2026EE}) is not repeated at the slot rate. This paper asks what this degree of freedom offers for \emph{channel acquisition}, a question that, to the best of our knowledge, remains unaddressed. \rev{The answer also matters for conventional S-only operation, in which temporal reconfiguration serves only for acquisition (Section~\ref{subsec:protocol}).}

\subsection{Key Observations}
Our answer rests on three observations. \emph{O1: The ST-DAL is a wave-domain space--time code.} If its phases are generated by a pseudo-random sequence whose seed is shared with the receiver, the sequence of diagonal responses is a \emph{known} Khatri--Rao space--time (KRST) code~\cite{Sidiropoulos2002KRST}, at no hardware cost and without affecting the scheduling role of the ST-DAL~\cite{Darsena2026STSIM}. Repeating a short pilot-plus-data block across the ST-DAL states makes the received signals a constrained PARAFAC tensor, which enables \emph{semi-blind} joint channel and symbol estimation, as in tensor space--time(--frequency) coding~\cite{deAlmeida2013DKRSTF,Favier2014TSTF,Ximenes2016}. \emph{O2: The fast axis alone is structurally insufficient.} The ST-SIM output lies in the range of the fixed S-only response, of dimension at most $Z$, and DAL-aided designs typically use $Z<V$ (e.g., $Z=9$ and $V=25$ in~\cite{Darsena2026STSIM}). Hence, \emph{no number of fast slots} can reveal the physical channel, only its projection onto a $Z$-dimensional subspace. \emph{O3: A slow internal-layer axis restores the missing dimensions.} Switching one internal layer among $J$ profiles changes the map itself, and the observations then follow a fourth-order \emph{nested PARAFAC} model~\cite{deAlmeida2013DKRSTF,Ximenes2016}, in which a fast code and a slow code act on the two sides of the inter-layer propagation matrix.

\begin{table}[t]
\centering
\caption{Positioning With Respect to Related SIM Works}
\label{tab:lit}
\footnotesize
\setlength{\tabcolsep}{3pt}
\begin{tabular}{@{}lccccc@{}}
\toprule
 & \cite{Yao2024SIMCE} & \cite{Ginige2025} & \cite{deAlmeida2026TenSIM} & \cite{Darsena2026STSIM} & This work\\
\midrule
Fast (ST) input layer & -- & -- & -- & \checkmark & \checkmark\\
Channel estimation & \checkmark & \checkmark & \checkmark & partial$^\dagger$ & \checkmark\\
Tensor model & -- & \checkmark & \checkmark & -- & \checkmark\\
Payload exploited (semi-blind) & -- & -- & -- & -- & \checkmark\\
Two-timescale (fast/slow) sounding & -- & -- & -- & -- & \checkmark\\
Identifiability with $Z<V$ & -- & -- & -- & -- & \checkmark\\
\bottomrule
\multicolumn{6}{@{}l@{}}{\scriptsize $^\dagger$Per-slot scalar effective channels for scheduling, not $\bH$.}
\end{tabular}
\end{table}

\subsection{Contributions}
Table~\ref{tab:lit} positions this work; our contributions are as follows.
\begin{enumerate}
\item \emph{A two-timescale semi-blind acquisition protocol for ST-SIM transmitters.} Each slot opens with a short acquisition block of $K$ symbol vectors ($K_p$ pilots and $K_d$ data), repeated across $M$ seeded ST-DAL states and $J$ internal-layer states and followed by fresh payload. The protocol uses the ST-DAL of~\cite{Darsena2026STSIM} unchanged and needs only $J-1$ switches of one internal layer. \rev{The approach also serves S-only SIMs whose input DAL is reconfigured only during acquisition.}
\item \emph{Two tensor models and their relation.} We derive a third-order constrained PARAFAC model for the fast axis and a fourth-order nested PARAFAC model, equivalently a Tucker-4 model with a sparse, physically defined core, for the two-axis case, give their unfoldings, and explain how they differ in observable subspace, identifiable target, and uniqueness. 
\item \emph{Identifiability.} We bound the rank of the sounding operator by $\min\{V,Q,J\min(Z,MN_t)\}$, which shows that the internal-layer axis is \emph{necessary} whenever $Z<V$. We prove a necessary and sufficient linear-algebraic condition for semi-blind identifiability of the channel and symbols up to one complex scalar, which a single pilot symbol removes. 
\item \emph{Receiver and bounds.} We develop a structured alternating least-squares (SALS) receiver whose closed-form updates enforce all the known structure of the tensor models, whose per-iteration cost does not depend on the number of sounding states, and whose finite-alphabet stage is an exact block minimization, so that its convergence follows from standard block-coordinate arguments. We also derive the deterministic semi-blind Cram\'er--Rao bound (CRB) and the known-data bound, and we use the latter to optimize the unit-modulus codes.
\item \emph{Evaluation.} With the Rayleigh--Sommerfeld SIM model and the geometry of~\cite{Darsena2026STSIM}, we validate the identifiability thresholds, show that a single pilot vector per slot suffices to reach the known-data bound with fewer pilots than pilot-only and S-only SIM training, and quantify the robustness to calibration and phase errors.
\end{enumerate}

\emph{Notation.} Scalars, vectors, matrices, and tensors are denoted by $a$, $\mathbf{a}$, $\mathbf{A}$, and $\mathcal{A}$; $(\cdot)^\T$, $(\cdot)^*$, $(\cdot)^\H$, and $(\cdot)^\dagger$ denote the transpose, conjugate, Hermitian transpose, and pseudo-inverse; $\otimes$, $\kr$, $\had$, and $\circ$ denote the Kronecker, Khatri--Rao, Hadamard, and outer products, with $\mathbf{A}\kr\mathbf{B}=[\mathbf{a}_1\otimes\mathbf{b}_1,\ldots,\mathbf{a}_R\otimes\mathbf{b}_R]$, so that the row index of $\mathbf{B}$ varies fastest. $\bone_n$ is the all-ones vector of length $n$, and $\bI_n$ is the identity. $\diag(\mathbf{a})$ is a diagonal matrix, $\vect(\cdot)$ stacks columns, $\rng(\cdot)$ is the column space, and $\|\cdot\|_\mathrm{F}$ is the Frobenius norm. $\bY_{\langle n\rangle}$ is the mode-$n$ unfolding of a tensor, whose columns are its mode-$n$ fibers, and $\bY_{(n_1n_2)|(n_3n_4)}$ a paired unfolding; composite indices are listed fastest first, and the column order of each unfolding is stated where it is used. $[\mathbf{A}]_{i,:}$ is the $i$th row of $\mathbf{A}$. For a tensor $\cT\in\CC^{I_1\times\cdots\times I_N}$ and $\mathbf{U}\in\CC^{J\times I_n}$, $\cT\times_n\mathbf{U}$ is the mode-$n$ product, with entries $\sum_{i_n=1}^{I_n}t_{i_1\cdots i_n\cdots i_N}u_{ji_n}$, which satisfies $(\cT\times_n\mathbf{U})\times_n\mathbf{U}'=\cT\times_n(\mathbf{U}'\mathbf{U})$~\cite{Kolda2009}. $\cI_{N,R}$ is the $N$th-order identity tensor of size $R\times\cdots\times R$, and $[\![\mathbf{U}_1,\mathbf{U}_2,\mathbf{U}_3]\!]\triangleq\cI_{3,R}\times_1\mathbf{U}_1\times_2\mathbf{U}_2\times_3\mathbf{U}_3$ is the third-order PARAFAC (CP) tensor with $R$ components and factors $\mathbf{U}_n\in\CC^{I_n\times R}$, whose entries are $\sum_{r=1}^{R}[\mathbf{U}_1]_{i_1r}[\mathbf{U}_2]_{i_2r}[\mathbf{U}_3]_{i_3r}$.

\section{System Model and Acquisition Protocol}\label{sec:model}
\subsection{ST-SIM Transmitter}
\begin{figure*}[t]
\centering
\begin{minipage}[b]{.6\textwidth}\centering
\includegraphics[width=\linewidth]{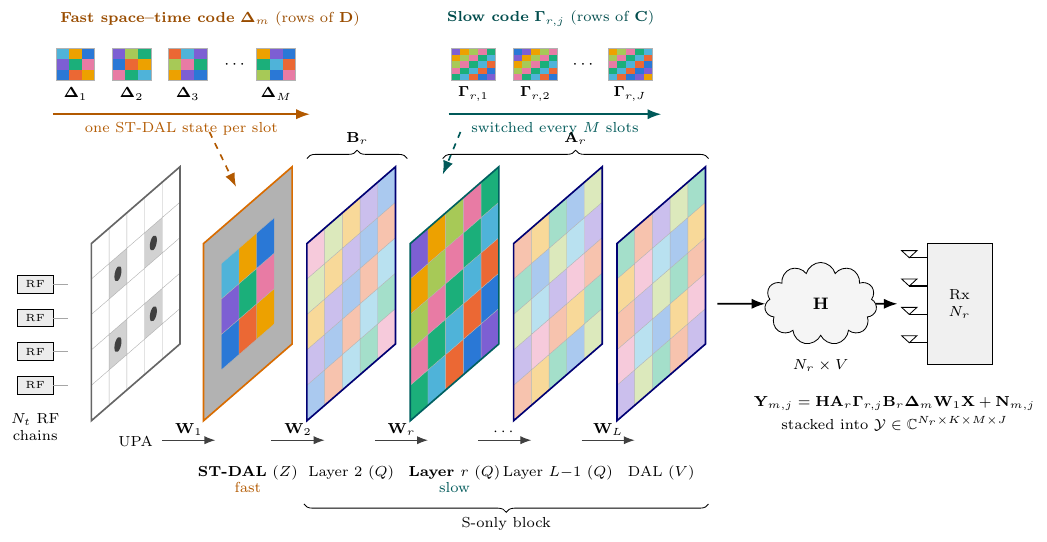}
\caption{\revT{ST-SIM with two-axis wave-domain ST coding. The ST-DAL (layer~$1$) is reprogrammed once per slot by the fast code (rows of $\bD$); the internal layer $r$, which splits the S-only block into $\Br$ and $\Ar$, switches among $J$ slow states (rows of $\bC$); all other layers stay fixed.}}
\label{fig:system}
\end{minipage}\hfill
\begin{minipage}[b]{.37\textwidth}\centering
\includegraphics[width=\linewidth]{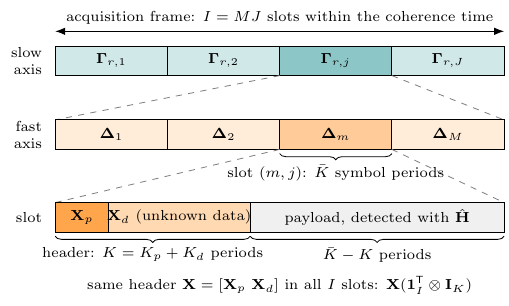}
\caption{\revT{Two-timescale acquisition frame: $J$ internal-layer states (slow axis), each spanning $M$ ST-DAL states (fast axis, one per slot). Each of the $I=MJ$ slots starts with the same acquisition block $\bX=[\bX_p\ \bX_d]$, followed by fresh payload.}}
\label{fig:frame}
\end{minipage}
\end{figure*}

We consider the narrowband, block-fading MIMO link of Fig.~\ref{fig:system}. The transmitter consists of a uniform planar array (UPA) with $N_t$ antennas, each with its own RF chain, followed by an $L$-layer transmissive ST-SIM with the DAL architecture of~\cite{Darsena2026STSIM}. Layer~$1$ is the ST-DAL, with $Z\ge N_t$ transmitting phase-controlled meta-atoms (the others absorb), reprogrammed once per slot. Layers $2,\ldots,L-1$ each have $Q\ge Z$ transmitting meta-atoms, while layer~$L$ is the terminal DAL, with $V\ge N_t$ radiating meta-atoms.
Layers $2,\ldots,L$ form the S-only block. They may be phase-controlled or amplitude-controlled~\cite{Darsena2025AP}. The receiver has $N_r\ge1$ antennas; $N_r=1$ covers a single-antenna user in the multiuser downlink of~\cite{Darsena2026STSIM}.

Following the Rayleigh--Sommerfeld model of~\cite{An2023SIM,Darsena2026STSIM}, which neglects backward reflections and mutual coupling (see~\cite{Nerini2024} for a multiport, physically consistent alternative), propagation from layer $\ell-1$ to layer $\ell$ is described by a matrix $\bW_\ell$ with entries
\begin{equation}\label{eq:RS}
[\bW_\ell]_{a,b}=\frac{A_{\rm e}\,s_{\rm lay}}{2\pi d_{a,b}^3}\,(1-\jmath\kappa_0d_{a,b})\,e^{\jmath\kappa_0d_{a,b}},
\end{equation}
where $d_{a,b}$ is the distance between element $b$ of layer $\ell-1$ and element $a$ of layer $\ell$, $A_{\rm e}$ is the element area, $s_{\rm lay}$ is the layer spacing, and $\kappa_0=2\pi/\lambda_0$. Here $\bW_1\in\CC^{Z\times N_t}$ (UPA to ST-DAL), $\bW_2\in\CC^{Q\times Z}$, $\bW_\ell\in\CC^{Q\times Q}$ for $3\le\ell\le L-1$, and $\bW_L\in\CC^{V\times Q}$. Let $\bGamma_\ell=\diag(\bgamma_\ell)$ collect the coefficients of the S-only layer $\ell$ and $\bGamma_{\rm dal}$ those of the terminal DAL. The fixed S-only response is
\begin{equation}\label{eq:G0}
\bG_0=\bGamma_{\rm dal}\bW_L\bGamma_{L-1}\bW_{L-1}\cdots\bGamma_2\bW_2\in\CC^{V\times Z}.
\end{equation}
In slot $m$, the ST-DAL applies $\bDelta_m=\diag(\bdelta_m)$ with $[\bdelta_m]_z=\beta e^{\jmath\psi_{m,z}}$, $\beta\le1$, so that the end-to-end response is $\bG_0\bDelta_m\bW_1$, the slot-wise form of~\cite[eqs.~(15)--(16)]{Darsena2026STSIM}. Since $\rank(\bG_0)\le Z$, we have  $\rng(\bG_0\bDelta_m\bW_1)\subseteq\rng(\bG_0),\quad\dim\rng(\bG_0)\le Z$
for every ST-DAL state. 


Fixing an intermediate layer $r\in\{2,\ldots,L-1\}$, preferably near the center of the stack, we  write $\bG_0=\Ar\bGamma_r\Br$, with
\begin{align}
\Ar&\triangleq\bGamma_{\rm dal}\bW_L\bGamma_{L-1}\cdots\bGamma_{r+1}\bW_{r+1}\in\CC^{V\times Q},\label{eq:Ar}\\
\Br&\triangleq\bW_r\bGamma_{r-1}\bW_{r-1}\cdots\bGamma_2\bW_2\in\CC^{Q\times Z},\label{eq:Br}
\end{align}
where an empty product is the identity. $\Ar$ and $\Br$ are the output and input sub-cascades around layer $r$. They depend only on the geometry and the fixed layers and are assumed to be calibrated. We study robustness to calibration errors in Section~\ref{sec:sim} and self-calibration in \revT{Section~\ref{subsec:calib}}.

\subsection{Two-Timescale Acquisition Protocol}\label{subsec:protocol}

Fig.~\ref{fig:frame} depicts the two-timescale acquisition frame, spanning $J$ internal configurations within one coherence interval. During configuration $j$, layer $r$ applies $\bGamma_{r,j}=\diag(\bgamma_j)$, $\bgamma_j\in\CC^{Q}$, while the ST-DAL cycles through the $M$ states $\bdelta_1,\ldots,\bdelta_M$. Each of the $I=MJ$ slots contains $\bar K$ symbol periods. The first $K\le\bar K$ form an \emph{acquisition block} carrying
\begin{equation}\label{eq:X}
\bX=[\bX_p\ \ \bX_d]\in\CC^{N_t\times K},\qquad K=K_p+K_d,
\end{equation}
where $\bX_p$ contains known pilots and $\bX_d\in\cA^{N_t\times K_d}$ unknown symbols from the alphabet $\cA$. The same block is sent in every slot, so the sequence of acquisition blocks transmitted over the frame is $\bX(\bone_I^\T\otimes\bI_K)\in\CC^{N_t\times IK}$. This repetition is the space--time coding operation, as in KRST coding~\cite{Sidiropoulos2002KRST}. The ST-SIM applies the code in the wave domain. The remaining $\bar K-K$ periods of each slot carry fresh payload.
(i)~\emph{Codes.} The fast code $\bD\in\CC^{M\times Z}$, whose $m$th row is $\bdelta_m^\T$, and the slow code $\bC\in\CC^{J\times Q}$, whose $j$th row is $\bgamma_j^\T$, are generated from a seed (or an optimized codebook, Section~\ref{sec:crb}) known at both ends. The ST-DAL therefore keeps the randomized behavior needed for opportunistic scheduling~\cite{Darsena2026STSIM}, while its states are known to the receiver. (ii)~\emph{Acquisition.} The receiver collects the signals received during the $I$ acquisition blocks and jointly estimates the channel and $\bX_d$ (Section~\ref{sec:rx}). (iii)~\emph{Payload.} The payload of slot $(m,j)$ is detected with the estimated effective channel $\hat\bH\Ar\bGamma_{r,j}\Br\bDelta_m\bW_1$. After acquisition, $\hat\bH$ can be used to resynthesize the S-only block~\cite{Darsena2025AP,Darsena2026STSIM} or for scheduling and precoding. \rev{To this end, $\hat\bH$ is fed back to the transmitter, possibly through limited feedback, which then operates in one of the two modes described below.}

We assume $MJT_s\le T$ (the channel is constant over the frame), that the transmitter and receiver are slot-synchronized, and that the internal layer settles within the slot guard time, with the internal layer switched only $J-1$ times per frame.

\rev{\emph{Operating modes after acquisition.} Once $\hat\bH$ is available at the transmitter, two operating modes can be envisaged. In the \emph{space--time mode}, the ST-SIM keeps operating as in~\cite{Darsena2026STSIM}: the ST-DAL is still reconfigured once per slot, e.g., to create the artificial channel fluctuations exploited for opportunistic scheduling, and the S-only block may be resynthesized from $\hat\bH$~\cite{Darsena2025AP,Darsena2026STSIM}. In the \emph{S-only mode}, the temporal modulation is disabled after acquisition, and the entire DAL-aided SIM, including the input DAL, is optimized from $\hat\bH$ (e.g., for wave-domain beamforming~\cite{An2023SIM,Darsena2025AP,An2025MUBF}) and kept in a fixed configuration during data transmission, until a new acquisition phase becomes necessary. In this mode, slot-rate reconfiguration is employed only during channel acquisition, and the proposed semi-blind receiver thus also serves conventional S-only SIM operation. 
Note that optimizing the whole stack, as in the S-only mode, changes $\bG_0$ and hence the effective channel $\bHb=\bH\bG_0$. It therefore requires $\bH$, which, when $Z<V$, is identifiable only through the slow axis (Corollary~\ref{cor:fast}).}

\subsection{Received Signal}
Let $\bH\in\CC^{N_r\times V}$ be the channel from the $V$ radiating meta-atoms to the receiver. Under the \rev{adiabatic approximation ($T_s\gg T_b$, with switching transients and memory effects negligible within the useful symbol intervals~\cite{Darsena2026STSIM,Darsena2026DualMode})}, the signal received during the acquisition block of slot $(m,j)$ is
\begin{equation}\label{eq:Ymj}
\bY_{m,j}=\bH\Ar\bGamma_{r,j}\Br\bDelta_m\bW_1\bX+\bN_{m,j}\in\CC^{N_r\times K},
\end{equation}
where the entries of $\bN_{m,j}$ are i.i.d.\ $\mathcal{CN}(0,\sigma^2)$. If the internal layer is not switched ($J=1$, $\bGamma_{r,1}=\bGamma_r$), \eqref{eq:Ymj} reduces to
\begin{equation}\label{eq:Ym}
\bY_m=\bHb\bDelta_m\bW_1\bX+\bN_m,\qquad \bHb\triangleq\bH\bG_0\in\CC^{N_r\times Z},
\end{equation}
where $\bHb$ is the \emph{effective} channel seen from the ST-DAL. Note that $\bDelta_m$ is diagonal; the KRST structure arises from the \emph{collection} $\{\bDelta_m\}_{m=1}^M$ once the slices are stacked.

\section{Tensor Signal Models}\label{sec:tensor}
\begin{figure}[t]
\centering
\begin{tikzpicture}[
  fac/.style={circle,draw,minimum size=6.6mm,inner sep=0pt,font=\scriptsize},
  known/.style={fac,fill=gray!22},
  unk/.style={fac,very thick,fill=white},
  hdot/.style={circle,fill=black,minimum size=2.1mm,inner sep=0pt},
  lab/.style={font=\scriptsize},
  idx/.style={font=\tiny,above,midway,inner sep=1.5pt},
  grp/.style={draw,dashed,rounded corners=3pt,inner sep=2.2pt},
  thick]
\node[lab] at (-1.35,1.95) {(a)};
\node[unk]   (aH) at (1.9,1.95) {$\bH$};
\node[known] (aG) at (3.0,1.95) {$\bG_0$};
\node[hdot]  (az) at (4.1,1.95) {};
\node[known] (aW) at (5.1,1.95) {$\bW_1$};
\node[unk]   (aX) at (6.2,1.95) {$\bX$};
\node[known] (aD) at (4.1,1.1) {$\bD$};
\draw (1.25,1.95) node[lab,left=-1pt] {$n$} -- (aH);
\draw (aH) -- node[idx] {$v$} (aG);
\draw (aG) -- node[idx] {$z$} (az);
\draw (az) -- node[idx] {$z$} (aW);
\draw (aW) -- node[idx] {$t$} (aX);
\draw (az) -- node[font=\tiny,right,midway,inner sep=1.5pt] {$z$} (aD);
\draw (aX) -- (6.85,1.95) node[lab,right=-1pt] {$k$};
\draw (aD) -- (4.1,0.65) node[lab,below=-1pt] {$m$};
\node[grp,fit=(aH)(aG),label={[lab,inner sep=1pt]above:$\bHb$}] {};
\node[grp,fit=(aW)(aX),label={[lab,inner sep=1pt]above:$\bS^\T$}] {};
\node[lab] at (-1.35,0) {(b)};
\node[unk]   (bH) at (0,0)   {$\bH$};
\node[known] (bA) at (1.05,0) {$\Ar$};
\node[hdot]  (bq) at (2.05,0) {};
\node[known] (bB) at (3.08,0) {$\Br$};
\node[hdot]  (bz) at (4.1,0) {};
\node[known] (bW) at (5.1,0) {$\bW_1$};
\node[unk]   (bX) at (6.2,0) {$\bX$};
\node[known] (bC) at (2.05,-0.82) {$\bC$};
\node[known] (bD) at (4.1,-0.82) {$\bD$};
\draw (-0.65,0) node[lab,left=-1pt] {$n$} -- (bH);
\draw (bH) -- node[idx] {$v$} (bA);
\draw (bA) -- node[idx] {$q$} (bq);
\draw (bq) -- node[idx] {$q$} (bB);
\draw (bB) -- node[idx] {$z$} (bz);
\draw (bz) -- node[idx] {$z$} (bW);
\draw (bW) -- node[idx] {$t$} (bX);
\draw (bq) -- node[font=\tiny,right,midway,inner sep=1.5pt] {$q$} (bC);
\draw (bz) -- node[font=\tiny,right,midway,inner sep=1.5pt] {$z$} (bD);
\draw (bX) -- (6.85,0) node[lab,right=-1pt] {$k$};
\draw (bC) -- (2.05,-1.25) node[lab,below=-1pt] {$j$};
\draw (bD) -- (4.1,-1.25) node[lab,below=-1pt] {$m$};
\node[grp,fit=(bH)(bA),label={[lab,inner sep=1pt]above:$\bF$}] {};
\node[grp,fit=(bW)(bX),label={[lab,inner sep=1pt]above:$\bS^\T$}] {};
\end{tikzpicture}
\caption{\revT{Tensor-network diagrams~\cite{Cichocki2016TN} of (a)~the third-order model~\eqref{eq:cp3tucker} and (b)~the fourth-order model~\eqref{eq:np4tucker}. White/gray circles: unknown/known matrices; edges: summed indices; dangling edges: modes of $\cY$; black dots: identity tensors (PARAFAC indices); dashed boxes: constrained factors. Cutting the edge left (right) of $\Br$ isolates $\cZ$~\eqref{eq:Zin} ($\cE$~\eqref{eq:Eout}).}}
\label{fig:tn}
\end{figure}
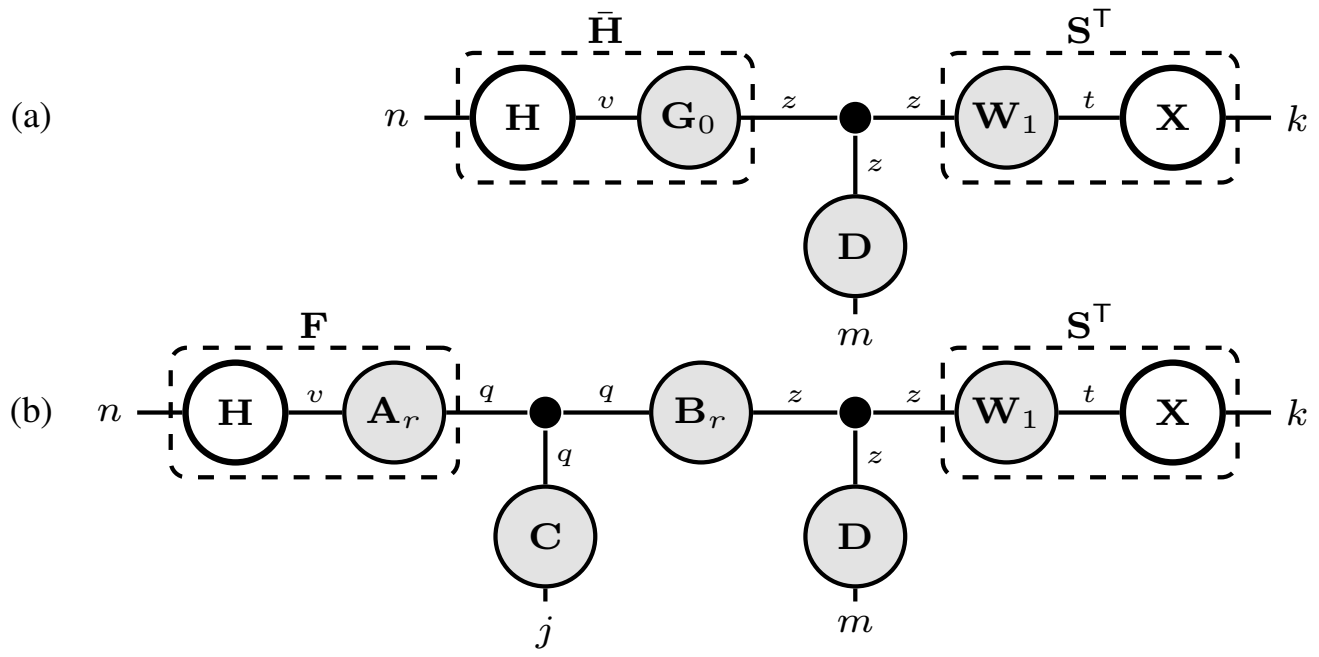

\begin{revTblock}
The signals received during the acquisition frame vary along four index sets, namely, the receive antennas ($n=1,\ldots,N_r$), the symbol periods of the acquisition block ($k=1,\ldots,K$), the fast ST-DAL states ($m=1,\ldots,M$), and the slow internal-layer states ($j=1,\ldots,J$). The same symbol matrix $\bX$ is transmitted in every slot, while the ST-SIM applies a different pair of diagonal responses in each sounding state. 
Arranging these signals as a tensor exposes their intrinsic structure. 

This section develops the corresponding tensor signal models. 
When only the fast axis is used ($J=1$), the received signals form a third-order \emph{constrained PARAFAC} tensor (Section~\ref{subsec:cp3}). When the internal layer is also switched, they form a fourth-order \emph{nested PARAFAC} tensor, in which two PARAFAC structures, one on each side of the switched layer, are coupled through the inter-layer propagation matrix $\Br$. 
Fig.~\ref{fig:tn} depicts both models as tensor networks.
\end{revTblock}

\subsection{\texorpdfstring{\revT{Common Tucker Form of the Received Signal Tensor}}{Common Tucker Form of the Received Signal Tensor}}\label{subsec:sounding}
\begin{revTblock}
Let the \emph{received signal tensor} $\cY\in\CC^{N_r\times K\times M\times J}$ collect the matrices~\eqref{eq:Ymj}, with $[\cY]_{n,k,m,j}=[\bY_{m,j}]_{n,k}$, and define the known \emph{sounding tensor} $\cP\in\CC^{V\times N_t\times M\times J}$, whose $(m,j)$th slice is the end-to-end ST-SIM response in that sounding state:
\begin{equation}\label{eq:Ptensor}
[\cP]_{:,:,m,j}=\Ar\bGamma_{r,j}\Br\bDelta_m\bW_1\in\CC^{V\times N_t}.
\end{equation}
In the absence of noise,~\eqref{eq:Ymj} reads $y_{nkmj}=\sum_{v=1}^{V}\sum_{t=1}^{N_t}h_{nv}\,x_{tk}\,p_{vtmj}$, that is,
\begin{equation}\label{eq:tuckerHX}
\cY=\cP\times_1\bH\times_2\bX^\T+\cN.
\end{equation}
This is a Tucker-$(2,4)$ model~\cite{Favier2014Overview}, i.e., a Tucker model of a fourth-order tensor in which only two modes carry a factor matrix. Its core $\cP$ is fixed by the hardware and the codes, and its only unknowns are the factor matrices $\bH$ (mode~1) and $\bX^\T$ (mode~2). Model~\eqref{eq:tuckerHX} shows at once that $\cY$ is bilinear in $(\bH,\bX)$, which is the property the receiver of Section~\ref{sec:rx} relies on.

The multilinear structure of $\cY$ is inherited from that of $\cP$. Since $\bDelta_m=\diag(\bdelta_m)$ and $\bGamma_{r,j}=\diag(\bgamma_j)$, where $\bdelta_m^\T$ and $\bgamma_j^\T$ are rows of $\bD$ and $\bC$, the entries of~\eqref{eq:Ptensor} are
\begin{equation}\label{eq:Pentries}
p_{vtmj}=\sum_{q=1}^{Q}\sum_{z=1}^{Z}[\Ar]_{vq}\,c_{jq}\,[\Br]_{qz}\,d_{mz}\,[\bW_1]_{zt}.
\end{equation}
In this double sum, modes~1 and~4 share the index $q$ of the internal-layer meta-atoms, as in a PARAFAC model, modes~2 and~3 share the index $z$ of the ST-DAL meta-atoms, and $\Br$ couples the two PARAFAC structures. This is the structure of a \emph{nested PARAFAC} model~\cite{deAlmeida2013DKRSTF,Ximenes2016}: $\cP$ is a nested PARAFAC tensor with known factors $\Ar$, $\bW_1^\T$, $\bD$, and $\bC$ and coupling matrix $\Br$. The models of the next two subsections follow from~\eqref{eq:tuckerHX} by absorbing $\bH$ and $\bX^\T$ into the factors of $\cP$, using $(\cT\times_n\mathbf{U})\times_n\mathbf{U}'=\cT\times_n(\mathbf{U}'\mathbf{U})$.
\end{revTblock}

\subsection{Third-Order Constrained PARAFAC (Fast Axis)}\label{subsec:cp3}
\begin{revTblock}
If the internal layer is not switched ($J=1$, $\bGamma_{r,1}=\bGamma_r$), the sum over $q$ in~\eqref{eq:Pentries} yields $\bG_0$ in~\eqref{eq:G0}, and $\cP$ reduces to the third-order tensor $\cP_3\in\CC^{V\times N_t\times M}$ with entries $\sum_{z}[\bG_0]_{vz}\,d_{mz}\,[\bW_1]_{zt}$, i.e.,
\begin{equation}\label{eq:P3}
\cP_3=[\![\bG_0,\ \bW_1^\T,\ \bD]\!].
\end{equation}
This is a PARAFAC tensor with three known factors and $Z$ components, one per transmitting ST-DAL meta-atom. Inserting~\eqref{eq:P3} into~\eqref{eq:tuckerHX} and absorbing $\bH$ and $\bX^\T$ into the first two factors yields $\cY=[\![\bH\bG_0,\ \bX^\T\bW_1^\T,\ \bD]\!]+\cN$.
\end{revTblock}

Define the structured symbol factor
\begin{equation}\label{eq:S}
\bS\triangleq(\bW_1\bX)^\T=\bX^\T\bW_1^\T\in\CC^{K\times Z}.
\end{equation}
Since $\rank(\bS)\le N_t<Z$, an unconstrained symbol factor would overparameterize the model. The constraint~\eqref{eq:S} ties all $Z$ columns to only $N_tK$ transmitted symbols.
Stacking $\bY_m$ in~\eqref{eq:Ym} as frontal slices of $\cY\in\CC^{N_r\times K\times M}$ gives
\begin{equation}\label{eq:cp3}
\cY=\sum_{z=1}^{Z}\bar{\mathbf{h}}_z\circ\mathbf{s}_z\circ\mathbf{d}_z+\cN=[\![\bHb,\bS,\bD]\!]+\cN,
\end{equation}
where $\bar{\mathbf{h}}_z$, $\mathbf{s}_z$, and $\mathbf{d}_z$ are the $z$th columns of $\bHb$, $\bS$, and $\bD$. Each rank-one component is tied to one ST-DAL meta-atom. \revT{Hence, $y_{nkm}=\sum_{z=1}^{Z}\bar h_{nz}\,s_{kz}\,d_{mz}$, and the $m$th slice is}
{\color{revtens}
\begin{equation}\label{eq:cp3slice}
\bY_m=\bHb\,\bDelta_m\,\bS^\T+\bN_m,\qquad \bDelta_m=\diag([\bD]_{m,:}),
\end{equation}
which is~\eqref{eq:Ym} with $\bS^\T=\bW_1\bX$. This is precisely the slice structure of KRST coding~\cite{Sidiropoulos2002KRST}: the $m$th slice is the product of a channel matrix, a diagonal matrix holding the $m$th row of the code, and the transposed symbol matrix. Here, however, the code is applied by the ST-DAL in the wave domain, and both the ``channel'' $\bHb$ and the ``symbols'' $\bS$ are constrained.

\emph{Constrained structure.} Model~\eqref{eq:cp3} is a constrained PARAFAC model~\cite{deAlmeida2008CONFAC,Favier2014Overview}, i.e., a PARAFAC model whose factors are products of the quantities of interest and known constraint matrices that encode the system structure. Here, $[\![\bHb,\bS,\bD]\!]=[\![\bH\bG_0,\,\bX^\T\bW_1^\T,\,\bD\bI_Z]\!]$, with constraint matrix $\bG_0\in\CC^{V\times Z}$ on the channel $\bH$, $\bW_1^\T\in\CC^{N_t\times Z}$ on the symbols $\bX^\T$, and $\bI_Z$ on the known code $\bD$. Absorbing the constraint matrices into the core gives the equivalent Tucker-3 model
\begin{equation}\label{eq:cp3tucker}
\cY=\cG_3\times_1\bH\times_2\bX^\T\times_3\bD+\cN,
\end{equation}
whose core $\cG_3=\cI_{3,Z}\times_1\bG_0\times_2\bW_1^\T\in\CC^{V\times N_t\times Z}$, with entries $[\cG_3]_{v,t,z}=[\bG_0]_{vz}[\bW_1]_{zt}$, is fixed by the stack. The two constraint matrices play different roles. The propagation $\bW_1$ from the UPA to the ST-DAL ties the $Z$ columns of $\bS$ to only $N_t$ transmitted streams, so that $k_{\bS}\le\rank(\bS)\le N_t<Z$ and Kruskal's uniqueness condition fails (Section~\ref{sec:ident}). The knowledge of $\bW_1$ and $\bD$ nonetheless makes the model identifiable. The fixed S-only response $\bG_0$, in turn, has rank at most $Z<V$. Hence, the received signals depend on $\bH$ only through $\bHb=\bH\bG_0$, i.e., only on the restriction of $\bH$ to $\rng(\bG_0)$. This is the algebraic form of observation O2, and the reason why $\bHb$, rather than $\bH$, is the target of the third-order model.

\emph{Unfoldings.}}
The unfoldings are
\begin{align}
\bY_{\langle1\rangle}&=\bHb(\bD\kr\bS)^\T+\bN_{\langle1\rangle}\in\CC^{N_r\times KM},\label{eq:cp3u1}\\
\bY_{\langle2\rangle}&=\bX^\T\big[(\bD\kr\bHb)\bW_1\big]^\T+\bN_{\langle2\rangle}\in\CC^{K\times N_rM},\label{eq:cp3u2}\\
\bY_{\langle3\rangle}&=\bD(\bS\kr\bHb)^\T+\bN_{\langle3\rangle}\in\CC^{M\times N_rK},\label{eq:cp3u3}
\end{align}
with columns ordered $(k,m)$, $(n,m)$, and $(n,k)$. \revT{They follow from the standard PARAFAC unfoldings~\cite{Kolda2009}, with~\eqref{eq:S} substituted into $\bS(\bD\kr\bHb)^\T$ in~\eqref{eq:cp3u2}. Each has a direct interpretation. The mode-1 unfolding $\bY_{\langle1\rangle}=[\bY_1,\ldots,\bY_M]$ concatenates the slices and is linear in $\bHb$, with the sounding matrix $(\bD\kr\bS)^\T=[\bDelta_1\bS^\T,\ldots,\bDelta_M\bS^\T]$ once the symbols are fixed. The mode-2 unfolding is linear in $\bX^\T$. Its right factor $(\bD\kr\bHb)\bW_1=[(\bHb\bDelta_1\bW_1)^\T,\ldots,(\bHb\bDelta_M\bW_1)^\T]^\T$ stacks the $M$ effective channels seen by the transmitted streams, which therefore behave as if they were received by $M$ virtual copies of the receive array. The mode-3 unfolding isolates the known code $\bD$ and yields the closed-form initialization of Section~\ref{sec:rx}.}

\subsection{Fourth-Order Nested PARAFAC  (Fast and Slow Axes)}\label{subsec:np4}
\revT{When the internal layer is also switched, inserting~\eqref{eq:Pentries} into~\eqref{eq:tuckerHX}, and absorbing $\bH$ into $\Ar$ and $\bX^\T$ into $\bW_1^\T$, shows that $\cY$ inherits the nested PARAFAC structure of $\cP$.}
With $\bF\triangleq\bH\Ar=[\mathbf{f}_1,\ldots,\mathbf{f}_Q]$, $b_{qz}\triangleq[\Br]_{q,z}$, and the columns $\mathbf{c}_q$ of $\bC$, the noiseless entries are
\begin{equation}\label{eq:scalar4}
y_{n,k,m,j}=\sum_{q=1}^{Q}\sum_{z=1}^{Z}f_{nq}\,c_{jq}\,b_{qz}\,s_{kz}\,d_{mz},
\end{equation}
that is,
\begin{equation}\label{eq:nested}
\cY=\sum_{q=1}^{Q}\sum_{z=1}^{Z}b_{qz}\,\mathbf{f}_q\circ\mathbf{s}_z\circ\mathbf{d}_z\circ\mathbf{c}_q+\cN.
\end{equation}
The pair $(\bF,\bC)$ shares the internal-layer index $q$, the pair $(\bS,\bD)$ shares the ST-DAL index $z$, and the inter-layer propagation matrix $\Br$ couples the two. Equivalently, \eqref{eq:nested} is a Tucker-4 model $\cY=\mathcal{B}\times_1\bF\times_2\bS\times_3\bD\times_4\bC$ with a sparse core $\mathcal{B}\in\CC^{Q\times Z\times Z\times Q}$, $[\mathcal{B}]_{q,z,z',q'}=b_{qz}\,\delta_{zz'}\delta_{qq'}$, fixed by the physics of the stack. \revT{It is a nested PARAFAC model with outer factors $\bF$, $\bS$, $\bD$, $\bC$ and coupling $\Br$, inherited from $\cP$.}

\begin{revTblock}
\emph{Constrained structure.} As in the third-order case, the outer factors are themselves constrained, $\bF=\bH\Ar$ and $\bS=\bX^\T\bW_1^\T$. In analogy with~\eqref{eq:cp3tucker},
\begin{equation}\label{eq:np4tucker}
\cY=\cG_4\times_1\bH\times_2\bX^\T\times_3\bD\times_4\bC+\cN,
\end{equation}
with the known core $\cG_4=\mathcal{B}\times_1\Ar\times_2\bW_1^\T\in\CC^{V\times N_t\times Z\times Q}$, whose entries are $[\cG_4]_{v,t,z,q}=[\Ar]_{vq}\,b_{qz}\,[\bW_1]_{zt}$. The model is therefore a \emph{constrained} nested PARAFAC model. The unknowns $\bH$ and $\bX$ enter only through the outer factors $\bF$ and $\bS$, whereas $\bD$, $\bC$, $\Br$, and the constraint matrices $\Ar$ and $\bW_1^\T$ are known.

\emph{Physical reading of the nesting.} The nesting mirrors the cascade of the stack on the two sides of the switched layer~$r$. On the transmit side, the field that impinges on layer~$r$ in slot~$m$ during symbol period~$k$ is $[\Br\bDelta_m\bW_1\bX]_{q,k}=\sum_{z}b_{qz}\,s_{kz}\,d_{mz}$. Collecting these fields in $\cZ\in\CC^{Q\times K\times M}$ gives the PARAFAC tensor
\begin{equation}\label{eq:Zin}
\cZ=[\![\Br,\ \bS,\ \bD]\!],\qquad [\cZ]_{:,:,m}=\Br\bDelta_m\bW_1\bX,
\end{equation}
with $Z$ components and a known first factor. Layer~$r$ then applies the slow code, and the output sub-cascade and the channel carry the field to the receiver, so that
\begin{equation}\label{eq:outer}
y_{nkmj}=\sum_{q=1}^{Q}f_{nq}\,c_{jq}\,[\cZ]_{qkm}.
\end{equation}
Hence, $\cY$ is a PARAFAC structure with $Q$ components in the modes $n$ and $j$, in which the PARAFAC tensor $\cZ$ plays the role of the remaining factor. A PARAFAC structure is thus nested in another one, hence the name of the model. Dually, the receive-side quantities form the PARAFAC tensor
\begin{equation}\label{eq:Eout}
\cE=[\![\bF,\ \bC,\ \Br^\T]\!]\in\CC^{N_r\times J\times Z},
\end{equation}
with $Q$ components, and $y_{nkmj}=\sum_{z=1}^{Z}[\cE]_{njz}\,s_{kz}\,d_{mz}$ is a PARAFAC structure with $Z$ components in the modes $k$ and $m$. The two tensors are summarized by the matrices
\end{revTblock}
\begin{equation}\label{eq:RE}
\bR\triangleq(\bD\kr\bS)\Br^\T\in\CC^{MK\times Q},\quad
\bE\triangleq(\bC\kr\bF)\Br\in\CC^{JN_r\times Z}.
\end{equation}
\begin{revTblock}
Indeed, $\bR^\T$ is the mode-1 unfolding of $\cZ$ (columns ordered $(k,m)$), and $\bE^\T$ is the mode-3 unfolding of $\cE$ (columns ordered $(n,j)$). Their blocks have a direct physical meaning. The $m$th block of $\bR$ is $\bS\bDelta_m\Br^\T=(\Br\bDelta_m\bW_1\bX)^\T$, the transposed field incident on layer~$r$ in slot~$m$. The $j$th block of $\bE$ is $\bF\bGamma_{r,j}\Br$, the effective channel seen from the ST-DAL when the internal layer is in state~$j$:
\begin{equation}\label{eq:Estack}
\bE=\begin{bmatrix}\bHb_1\\ \vdots\\ \bHb_J\end{bmatrix},\qquad \bHb_j\triangleq\bH\bG_j,\qquad \bG_j\triangleq\Ar\bGamma_{r,j}\Br,
\end{equation}
where $\bG_j\in\CC^{V\times Z}$ is the S-only response in state~$j$ (cf.~\eqref{eq:G0}).

\emph{Coupled third-order models.} By~\eqref{eq:Estack}, fixing $j$ in~\eqref{eq:nested} gives
\begin{equation}\label{eq:coupled}
\cY^{(j)}=[\![\bHb_j,\ \bS,\ \bD]\!]+\cN^{(j)},\qquad j=1,\ldots,J,
\end{equation}
where $\cY^{(j)}\in\CC^{N_r\times K\times M}$ has entries $[\cY]_{n,k,m,j}$. The fourth-order model is thus a set of $J$ third-order constrained PARAFAC models of the form~\eqref{eq:cp3}. They share the symbol factor $\bS$ and the fast code $\bD$, and their effective channels $\bHb_j=\bH\bG_j$ are coupled through the common physical channel. Each of them reveals $\bH$ only on $\rng(\bG_j)$, but together they reveal it on $\sum_{j}\rng(\bG_j)$. This is the mechanism behind observation O3, which Proposition~\ref{prop:rankP} quantifies.

\end{revTblock}
\revT{\emph{Unfoldings.}} The single-mode unfoldings are
\begin{align}
\bY_{\langle1\rangle}&=\bF(\bC\kr\bR)^\T+\bN_{\langle1\rangle}\in\CC^{N_r\times KMJ},\label{eq:u1}\\
\bY_{\langle2\rangle}&=\bX^\T\big[(\bD\kr\bE)\bW_1\big]^\T+\bN_{\langle2\rangle}\in\CC^{K\times N_rJM},\label{eq:u2}\\
\bY_{\langle3\rangle}&=\bD(\bS\kr\bE)^\T+\bN_{\langle3\rangle}\in\CC^{M\times N_rJK},\label{eq:u3}\\
\bY_{\langle4\rangle}&=\bC(\bF\kr\bR)^\T+\bN_{\langle4\rangle}\in\CC^{J\times KMN_r},\label{eq:u4}
\end{align}
with columns ordered $(k,m,j)$, $(n,j,m)$, $(n,j,k)$, and $(k,m,n)$. \revT{Unfoldings~\eqref{eq:u1} and~\eqref{eq:u4} follow from~\eqref{eq:outer}, which treats $\cZ$ (i.e., $\bR$) as a factor, and~\eqref{eq:u2} and~\eqref{eq:u3} follow from its dual, which treats $\cE$ (i.e., $\bE$) as a factor; in~\eqref{eq:u2}, \eqref{eq:S} has been substituted. As in the third-order case, \eqref{eq:u1} is linear in $\bF$, and hence in $\bH$, \eqref{eq:u2} is linear in $\bX^\T$, and~\eqref{eq:u3}--\eqref{eq:u4} isolate the known codes.} Grouping the factors that share $q$ and those that share $z$ gives the nested PARAFAC signature~\cite{deAlmeida2013DKRSTF,Ximenes2016}
\begin{equation}\label{eq:paired}
\bY_{(14)|(23)}=(\bC\kr\bF)\,\Br\,(\bD\kr\bS)^\T+\bN_{(14)|(23)},
\end{equation}
with rows indexed by $(n,j)$ and columns by $(k,m)$. This expression displays the physical channel, the slow code, the inter-layer coupling, the fast code, and the structured symbols in a double-Khatri-Rao product factorization form.
\ \revT{Its rank is at most $\min(Q,Z)$, and its vectorized form}
{\color{revtens}
\begin{equation}\label{eq:vecBr}
\begin{split}
\vect\big(\bY_{(14)|(23)}\big)={}&\big[(\bD\kr\bS)\otimes(\bC\kr\bF)\big]\vect(\Br)\\
&+\vect\big(\bN_{(14)|(23)}\big)
\end{split}
\end{equation}
is linear in the coupling matrix, which underlies the self-calibration of $\Br$ in Section~\ref{subsec:calib}. Finally, each matrix slice of~\eqref{eq:nested}, $\bY_{m,j}=\bF\bGamma_{r,j}\Br\bDelta_m\bS^\T+\bN_{m,j}$, recovers~\eqref{eq:Ymj} and has a PARATUCK-2-type structure~\cite{Favier2014Overview}, in which the two diagonal matrices are driven by different modes, the slow and fast codes acting on the two sides of $\Br$.\par}

\begin{table*}[t]
\centering
\caption{Third-Order Constrained PARAFAC \textit{versus} Fourth-Order Nested PARAFAC Modeling of the Received Signal Tensor}
\label{tab:3vs4}
\footnotesize
\renewcommand{\arraystretch}{1.15}
\begin{tabular}{@{}>{\raggedright\arraybackslash}p{3.1cm}>{\raggedright\arraybackslash}p{6.6cm}>{\raggedright\arraybackslash}p{7.1cm}@{}}
\toprule
 & Third-order constrained PARAFAC~\eqref{eq:cp3} & Fourth-order nested PARAFAC~\eqref{eq:nested}\\
\midrule
Diversity axes & fast ST-DAL states only ($I=M$) & fast ST-DAL states $\times$ slow internal-layer states ($I=MJ$)\\
Where the codes act & diagonal code \emph{before} the fixed map $\bG_0$ & one diagonal code before $\Br$ and one between $\Br$ and $\Ar$, inside the stack\\
Model class & CP of rank $Z$; one factor known ($\bD$), one constrained ($\bS$)\revT{; Tucker-3 with known core $\cG_3$~\eqref{eq:cp3tucker}, constraint matrices $\bG_0$ and $\bW_1^\T$} & Tucker-4 with sparse core $\Br$; two CP blocks coupled through $\Br$; not CP in general\revT{; $J$ coupled third-order models~\eqref{eq:coupled}}\\
Observable subspace of $\CC^V$ & $\rng(\bG_0)$, fixed, of dimension $\le\min(V,Z,MN_t)$ & $\sum_j\rng(\Ar\bGamma_{r,j}\Br)$, of dimension $\le\min\{V,Q,J\min(Z,MN_t)\}$\\
Identifiable target & effective channel $\bHb=\bH\bG_0$ ($N_rZ$ unknowns) & physical channel $\bH$ ($N_rV$ unknowns), or $\bF=\bH\Ar$\\
Semi-blind dimension count & $N_r(MN_t-Z)\ge N_t^2-1$ & $N_r(MJN_t-V)\ge N_t^2-1$ and $J\min(Z,MN_t)\ge V$\\
Use of the estimate & detection and scheduling with the S-only block fixed & resynthesis of the S-only block \rev{or of the whole SIM (S-only mode)}, beamforming, precoding\\
\bottomrule
\end{tabular}
\end{table*}

\subsection{\texorpdfstring{\revT{Contrasting the Third- and Fourth-Order Tensor Models}}{Contrasting the Third- and Fourth-Order Tensor Models}}\label{subsec:3vs4}
\revT{Table~\ref{tab:3vs4} summarizes the differences between the two models. The essential one is the position of the codes in the cascade. In~\eqref{eq:cp3}, the only time-varying element is a diagonal operator in front of the fixed map $\bG_0$, so the transmitted field always lies in the same $Z$-dimensional subspace, and only $\bHb$ is identifiable. This suffices for detection and scheduling as long as the S-only block is not reconfigured. In~\eqref{eq:nested}, the slow code sits inside the stack, between $\Br$ and $\Ar$, so that each internal state maps the input onto a different subspace, and the $J$ coupled models~\eqref{eq:coupled} jointly identify the physical channel $\bH$, which is needed to resynthesize the S-only block}\rev{, or the whole SIM for S-only operation after acquisition (Section~\ref{subsec:protocol})}\revT{. The price is $J-1$ additional switches of one internal layer, while Lemma~\ref{lem:gram} below keeps the per-iteration cost of the receiver independent of $MJ$.}

\subsection{Unified Sounding Operator Form}\label{subsec:matrix}
Index the sounding states by $i\leftrightarrow(m,j)$, $i=(j-1)M+m$, and define the known \emph{sounding operators}
\begin{equation}\label{eq:Pi}
\bP_i\triangleq\Ar\bGamma_{r,j}\Br\bDelta_m\bW_1\in\CC^{V\times N_t},\quad \bP\triangleq[\bP_1,\ldots,\bP_I],
\end{equation}
so that $\bY_i=\bH\bP_i\bX+\bN_i$. \revT{The $\bP_i$ are the matrix slices~\eqref{eq:Ptensor} of the sounding tensor, and $\bP$ is its mode-1 unfolding with columns ordered $(t,m,j)$.} For the effective channel with $J=1$, replace $(\bH,\bP_i,V)$ by $(\bHb,\bDelta_m\bW_1,Z)$. Horizontal and vertical stacking give the two bilinear forms
\begin{align}
\bY_{\rm h}&\triangleq[\bY_1,\ldots,\bY_I]=\bH\bPhi(\bX)+\bN_{\rm h},\label{eq:Yh}\\
\bY_{\rm v}&\triangleq[\bY_1^\T,\ldots,\bY_I^\T]^\T=\bOmega(\bH)\bX+\bN_{\rm v},\label{eq:Yv}
\end{align}
with $\bPhi(\bX)\triangleq\bP(\bI_I\otimes\bX)=\Ar(\bC\kr\bR)^\T\in\CC^{V\times IK}$ and $\bOmega(\bH)\triangleq[(\bH\bP_1)^\T,\ldots,(\bH\bP_I)^\T]^\T\in\CC^{IN_r\times N_t}$. Hence $\bY_{\rm h}=\bY_{\langle1\rangle}$ with $\bF=\bH\Ar$, and $\bY_{\rm v}$ is a row permutation of $\bY_{\langle2\rangle}^\T$. \revT{Equivalently, \eqref{eq:Yh} and~\eqref{eq:Yv} are the mode-1 unfolding and the transposed mode-2 unfolding (columns ordered $(n,m,j)$) of the Tucker form~\eqref{eq:tuckerHX}, written with $\bH$ and $\bX$ as the unknowns.}

\begin{lemma}[Hadamard Gram identities]\label{lem:gram}
For any $\bX$ and $\bH$, let $\boldsymbol{\Sigma}_x\triangleq\bW_1\bX\bX^\H\bW_1^\H$, $\boldsymbol{\Sigma}_h\triangleq\Ar^\H\bH^\H\bH\Ar$,
\begin{equation*}
\boldsymbol{\Xi}_x\triangleq\Br\big[\boldsymbol{\Sigma}_x\had(\bD^\T\bD^*)\big]\Br^\H,\quad
\boldsymbol{\Xi}_h\triangleq\Br^\H\big[\boldsymbol{\Sigma}_h\had(\bC^\H\bC)\big]\Br.
\end{equation*}
Then
\begin{align}
\bPhi(\bX)\bPhi(\bX)^\H&=\Ar\big[\boldsymbol{\Xi}_x\had(\bC^\T\bC^*)\big]\Ar^\H,\label{eq:gramPhi}\\
\bOmega(\bH)^\H\bOmega(\bH)&=\bW_1^\H\big[\boldsymbol{\Xi}_h\had(\bD^\H\bD)\big]\bW_1.\label{eq:gramOmega}
\end{align}
\end{lemma}
\begin{IEEEproof}
See Appendix~\ref{app:gram}.
\end{IEEEproof}

Using these identities, we compute the Gram matrices $\bD^\T\bD^*$ and $\bC^\T\bC^*$ once. 
If $M\ge Z$ and $\bD$ has orthogonal columns, then $\bD^\T\bD^*=M\beta^2\bI_Z$ and the fast code whitens the input-side covariance, replacing $\boldsymbol{\Sigma}_x$ by its diagonal. When $M<Z$, orthogonality is impossible, and the Schur product theorem gives $\rank[\boldsymbol{\Sigma}_x\had(\bD^\T\bD^*)]\le N_tM$ (Proposition~\ref{prop:rankP}).

\section{Identifiability}\label{sec:ident}
We distinguish three targets: (a) the effective channel $\bHb=\bH\bG_0$ (or $\bF=\bH\Ar$); (b) the physical channel $\bH$; and (c) a self-calibrating target in which $\Br$ is also unknown (\revT{Section~\ref{subsec:calib}}). Unless stated otherwise, $\bW_1$, $\Ar$, $\Br$, $\bD$, and $\bC$ are known, and the target is $\bH$. Classical uniqueness results are of little use here. If all three factors in~\eqref{eq:cp3} were unknown, Kruskal's sufficient condition $k_{\bHb}+k_{\bS}+k_{\bD}\ge2Z+2$~\cite{Kruskal1977} would fail, since $k_{\bS}\le N_t<Z$. The problem is well posed given knowledge of the codes and propagation operators, together with constraint~\eqref{eq:S}.

\subsection{Rank of the Sounding Operator}
\begin{proposition}\label{prop:rankP}
For any codes $\bD$ and $\bC$,
\begin{equation}\label{eq:rankP}
\rank(\bP)\le\min\big\{V,\ \rank(\Ar),\ J\min(Z,MN_t)\big\},
\end{equation}
and, for $J=1$, $\rank(\bP)\le\min\{\rank(\bG_0),MN_t\}\le\min\{V,Z,MN_t\}$.
\end{proposition}
\begin{IEEEproof}
See Appendix~\ref{app:rank}.
\end{IEEEproof}

For pseudo-random phase codes and Rayleigh--Sommerfeld sub-cascades, \eqref{eq:rankP} holds with equality in every tested configuration (Table~\ref{tab:rank}).

\begin{corollary}[Fast axis alone]\label{cor:fast}
If $J=1$ and $Z<V$, then $\bH$ is not identifiable, for any $M$, pilot design, or receiver, since every $\bH'=\bH+\bH_\perp$ with $\bH_\perp\bG_0=\mathbf{0}$ produces the same observations. Only $\bHb=\bH\bG_0$ is identifiable.
\end{corollary}

\begin{corollary}[Sounding states]\label{cor:minI}
Identifying $\bH$ requires $\rank(\Ar)=V$ (hence $Q\ge V$) and $J\min(Z,MN_t)\ge V$. In particular, fast states add rank only while $MN_t\le Z$. Beyond that point, additional rank must come from the slow axis. With $MN_t\le Z$, the condition reads $MJN_t\ge V$. Note that the $I$ sounding states act as $I$ \emph{virtual} copies of the $N_t$ RF chains.
\end{corollary}

\begin{table}[t]
\centering
\caption{Numerical Rank of $\bP$ Versus~\eqref{eq:rankP} ($N_t=4$, $Z=9$, $Q=V=25$)}
\label{tab:rank}
\footnotesize
\setlength{\tabcolsep}{3.2pt}
\begin{tabular}{@{}lcccccccc@{}}
\toprule
$(M,J)$ & $(1,1)$ & $(2,1)$ & $(3,1)$ & $(8,1)$ & $(3,2)$ & $(2,3)$ & $(3,3)$ & $(8,4)$\\
\midrule
$\rank(\bP)$ & 4 & 8 & 9 & 9 & 18 & 24 & 25 & 25\\
Bound~\eqref{eq:rankP} & 4 & 8 & 9 & 9 & 18 & 24 & 25 & 25\\
\bottomrule
\end{tabular}
\end{table}

\subsection{Supervised (Pilot-Only) Identifiability}
With pilots only, $\bY_{\rm h}^{(p)}=\bH\bPhi(\bX_p)+\bN$, and the least-squares (LS) estimate $\hat\bH=\bY_{\rm h}^{(p)}\bPhi(\bX_p)^\dagger$ is unique if and only if $\rank\bPhi(\bX_p)=V$. Since $\rank\bPhi(\bX_p)\le\min\{\rank(\bP),I\min(K_p,N_t)\}$, supervised estimation needs
\begin{equation}\label{eq:pilotcond}
IK_p\ge V\quad(K_p\le N_t),
\end{equation}
i.e., at least $V$ pilot periods per coherence interval. This is the same order as conventional S-only training~\cite{Yao2024SIMCE},~\cite{Darsena2026STSIM}.

\subsection{Semi-Blind Identifiability}
We now let the transmitted symbols be unknown, except for a few pilots, and ask when $(\bH,\bX)$ is determined by the noiseless observations $\{\bH\bP_i\bX\}_{i=1}^I$. The product is invariant to $(\bH,\bX)\mapsto(\alpha\bH,\alpha^{-1}\bX)$, $\alpha\ne0$. Given $\bH$, define the linear map
\begin{equation}\label{eq:Lmap}
\cL_{\bH}(\bH',\bU)\triangleq\bH'\bP-\bH\bP(\bI_I\otimes\bU),
\end{equation}
from $\CC^{N_r\times V}\times\CC^{N_t\times N_t}$ to $\CC^{N_r\times IN_t}$. Acting on $[\vect(\bH')^\T,\vect(\bU)^\T]^\T$, its matrix is $\mathbf{L}_{\bH}=[\,\bP^\T\otimes\bI_{N_r}\ \ {-\boldsymbol{\Theta}_{\bH}}\,]\in\CC^{IN_tN_r\times(N_rV+N_t^2)}$, where
\begin{equation}\label{eq:Kmat}
\boldsymbol{\Theta}_{\bH}\triangleq\big[(\bI_{N_t}\otimes\bH\bP_1)^\T,\ldots,(\bI_{N_t}\otimes\bH\bP_I)^\T\big]^\T.
\end{equation}
Since $(\bH,\bI_{N_t})\in\ker\cL_{\bH}$ always, $\rank(\mathbf{L}_{\bH})\le N_rV+N_t^2-1$.

\begin{theorem}[Semi-blind identifiability]\label{thm:sb}
Assume (A1) $\rank(\bX)=N_t$; (A2) $\rank\bOmega(\bH)=N_t$; and (A3) $\rank(\mathbf{L}_{\bH})=N_rV+N_t^2-1$, i.e., $\dim\ker\cL_{\bH}=1$. If $\bH'\bP_i\bX'=\bH\bP_i\bX$ for all $i$, then $\bH'=\alpha\bH$ and $\bX'=\alpha^{-1}\bX$ for some $\alpha\ne0$. If, in addition, $\bX$ has one known nonzero entry, then $(\bH',\bX')=(\bH,\bX)$. Conversely, if (A1)--(A2) hold but (A3) fails, there exist data-consistent pairs not of this form.
\end{theorem}
\begin{IEEEproof}
See Appendix~\ref{app:thm}.
\end{IEEEproof}

\begin{corollary}[Dimension count]\label{cor:count}
(A3) requires $\rank(\bP)=V$ and
\begin{equation}\label{eq:count}
N_r\,(MJN_t-V)\ \ge\ N_t^2-1.
\end{equation}
For the effective channel ($J=1$), the condition becomes $\rank([\bDelta_1\bW_1,\ldots,\bDelta_M\bW_1])=Z$ and $N_r(MN_t-Z)\ge N_t^2-1$.
\end{corollary}

\begin{remark}[Genericity and single-pilot operation]\label{rem:generic}
The entries of $\mathbf{L}_{\bH}$ are polynomial in $\bH$ and analytic in the code phases. Hence, if (A3) holds at one point, it holds for almost every channel and code realization. The same applies to (A2). \revT{For $N_t=4$, $Z=9$, and $Q=V=25$, the smallest configurations satisfying (A3) in random realizations are $M=6$, $5$, and $4$ for $N_r=1$, $2$, and $4$ when the target is $\bHb$ ($J=1$), and $(M,J)=(4,3)$ or $(3,4)$, but not $(3,3)$, for $N_r=1$ and $(M,J)=(3,3)$ for $N_r\in\{2,4\}$ when the target is $\bH$.} In every tested case, (A3) holds \emph{exactly} when~\eqref{eq:count} and $\rank(\bP)=V$ hold, which supports the conjecture that~\eqref{eq:count} is generically sufficient. By Theorem~\ref{thm:sb}, a single known symbol, and hence a single pilot vector ($K_p=1$), resolves the only remaining ambiguity, whereas~\eqref{eq:pilotcond} requires $K_p\ge\lceil V/I\rceil$. Semi-blind operation trades pilot periods for sounding states. Note that condition \eqref{eq:count} exceeds the supervised requirement $IN_t\ge V$ by $(N_t^2-1)/N_r$ sounding dimensions, a margin that vanishes as $N_r$ grows. The finite alphabet provides additional, discrete identifiability that Theorem~\ref{thm:sb} does not use (see Section~\ref{sec:sim}).
\end{remark}


\section{Semi-Blind Receiver}\label{sec:rx}
The received signals are linear in the channel for fixed symbols, through~\eqref{eq:u1} or~\eqref{eq:Yh}, and linear in the symbols for a fixed channel, through~\eqref{eq:u2} or~\eqref{eq:Yv}. The proposed structured ALS (SALS) receiver alternates between these two problems and enforces in each update all known structure: $\bD$, $\bC$, $\Ar$, $\Br$, and $\bS=\bX^\T\bW_1^\T$. The pilots enter only through fixed columns of $\bX$, which removes the scalar ambiguity of Theorem~\ref{thm:sb}, and the finite alphabet is exploited in a second, discrete stage. 

\subsection{ML Criterion and SALS Updates}\label{subsec:sals}
Under white Gaussian noise, the maximum-likelihood (ML) criterion for $(\bH,\bX_d)$ is
\begin{equation}\label{eq:crit}
\begin{aligned}
\min_{\bH,\,\bX_d\in\cA^{N_t\times K_d}}\ &f(\bH,\bX_d),\\
f(\bH,\bX_d)&\triangleq\sum_{j=1}^{J}\sum_{m=1}^{M}\big\|\bY_{m,j}-\bH\bP_{m,j}[\bX_p\ \bX_d]\big\|_\mathrm{F}^2,
\end{aligned}
\end{equation}
with $\bP_{m,j}=\Ar\bGamma_{r,j}\Br\bDelta_m\bW_1$. It reduces to a criterion in $(\bHb,\bX_d)$ when $J=1$. Since~\eqref{eq:crit} is bilinear, we alternate between two exact block minimizations. First, we relax the alphabet to $\CC$ and then restore it.

\emph{$\bH$-update.} From~\eqref{eq:Yh},
\begin{equation}\label{eq:Hupd}
\hat\bH=\Big(\sum_{i=1}^{I}\bY_i\bX^\H\bP_i^\H\Big)\big[\bPhi(\bX)\bPhi(\bX)^\H\big]^{-1},
\end{equation}
with the Gram matrix formed through~\eqref{eq:gramPhi}. In tensor form, this is the mode-1 LS problem $\hat\bF=\bY_{\langle1\rangle}[(\bC\kr\bR)^\T]^\dagger$ with $\bF=\bH\Ar$ imposed.

\emph{$\bX_d$-update, continuous stage.} Using only the data columns $\bY_i^{(d)}$ of~\eqref{eq:Yv},
\begin{equation}\label{eq:Xupd}
\hat\bX_d=\big[\bOmega(\bH)^\H\bOmega(\bH)\big]^{-1}\sum_{i=1}^{I}(\bH\bP_i)^\H\bY_i^{(d)},
\end{equation}
with the Gram matrix given by~\eqref{eq:gramOmega}. In tensor form, this is the structured mode-2 equation $\bY_{\langle2\rangle}^{(d)}=\bX_d^\T[(\bD\kr\bE)\bW_1]^\T$, solved directly in the transmit-antenna domain.

\emph{$\bX_d$-update, discrete stage.} Given $\bH$, the criterion~\eqref{eq:crit} separates over the data columns $k$:
\begin{equation}\label{eq:Xml}
\hat{\mathbf{x}}_k=\arg\min_{\mathbf{x}\in\cA^{N_t}}\big\|\mathbf{y}_{{\rm v},k}-\bOmega(\bH)\mathbf{x}\big\|_2^2,
\end{equation}
where $\mathbf{y}_{{\rm v},k}$ is the $k$th data column of $\bY_{\rm v}$. Problem~\eqref{eq:Xml} is an $N_t$-dimensional ML detection with an $IN_r\times N_t$ ``channel'' $\bOmega(\bH)$ that is tall and well-conditioned. It is solved exactly by enumeration for small $|\cA|^{N_t}$ 
or, in general, by sphere decoding. Since~\eqref{eq:Xml} is an \emph{exact} block minimization over the alphabet, unlike a hard projection of~\eqref{eq:Xupd}, the cost is monotone in the discrete stage (Remark~\ref{rem:conv}). 

\subsection{Uniqueness of the Alternating Subproblems}\label{subsec:uniq}
The $\bH$-update~\eqref{eq:Hupd} (given $\bX$) is unique if and only if $\rank\bPhi(\bX)=V$, and the $\bX_d$-update~\eqref{eq:Xupd} (given $\bH$) is unique if and only if $\rank\bOmega(\bH)=N_t$, which generically requires only $IN_r\ge N_t$. If $\bF=\bH\Ar$ is estimated instead, uniqueness requires $\rank(\bC\kr\bR)=Q$, and recovering $\bH=\bF\Ar^\dagger$ further requires $\rank(\Ar)=V$. Estimating $\bH$ directly involves fewer unknowns when $V<Q$ and avoids amplifying the small singular values of $\Ar$.

\subsection{Pilot Anchoring, Initialization, and Convergence}\label{subsec:init}
\emph{Pilot anchoring and initialization.} The pilot columns are never updated. Thus, every iterate satisfies the pilot constraint, and the scalar ambiguity of Theorem~\ref{thm:sb} remains fixed throughout, with no \emph{a posteriori} correction. We initialize with the regularized pilot-only estimate $\hat\bH^{(0)}=\bY_{\rm h}^{(p)}\bPhi(\bX_p)^\H[\bPhi(\bX_p)\bPhi(\bX_p)^\H+\rho\bI_V]^{-1}$, where $\bY_{\rm h}^{(p)}$ collects the pilot columns of $\bY_{\rm h}$. With $\rho=\sigma^2$, this is the pilot-only LMMSE estimate under a unit-variance prior; as $\rho\to0$, it tends to the minimum-norm LS solution. It is defined even when~\eqref{eq:pilotcond} fails (e.g., $K_p=1$). If $J=1$ and $M\ge Z$, a closed-form Khatri--Rao factorization initialization is also available from $(\bS\kr\bHb)^\T=\bD^\dagger\bY_{\langle3\rangle}$~\cite{Sidiropoulos2017}. Note that \eqref{eq:crit} may have spurious stationary points, which are rarely encountered near the identifiability boundary. They are easy to detect because their residual exceeds the noise level. We therefore use an optional residual test. If $f>1.2\,\sigma^2(IN_rK-N_rV)$ at termination, SALS restarts from a perturbed or random initialization, and we keep the lowest cost solution. In the main setting of Section~\ref{sec:sim}, the test was never triggered in $1500$ realizations between $0$ and $30$~dB.

\begin{algorithm}[t]
\caption{SALS Semi-Blind Receiver for the ST-SIM}\label{alg:sals}
\begin{algorithmic}[1]
\Require $\{\bY_{m,j}\}$, $\bX_p$, $\bW_1$, $\Ar$, $\Br$, $\bD$, $\bC$; $\tau$, $T_{\rm c}$, $T_{\max}$
\State Precompute $\bD^\T\bD^*$, $\bC^\T\bC^*$, $\{\bP_i\}$; $\hat\bH\gets\hat\bH^{(0)}$
\State \textit{Continuous stage:}
\For{$t=1,\ldots,T_{\rm c}$}
  \State $\hat\bX_d\gets$~\eqref{eq:Xupd};\quad $\hat\bH\gets$~\eqref{eq:Hupd} with $\hat\bX=[\bX_p\ \hat\bX_d]$
  \State \textbf{break} if the relative decrease of $f$ is below $\tau$
\EndFor
\State \textit{Discrete stage:}
\Repeat
  \State $\hat\bX_d\gets$~\eqref{eq:Xml} for every data column
  \State $\hat\bH\gets$~\eqref{eq:Hupd} with $\hat\bX=[\bX_p\ \hat\bX_d]$
\Until{$\hat\bX_d$ is unchanged or $T_{\max}$ iterations}
\State (optional) restart if the residual test fails; keep the lowest $f$
\State \Return $\hat\bH$, $\hat\bX_d$ (and $\hat\bHb=\hat\bH\bG_0$ if needed)
\end{algorithmic}
\end{algorithm}

\begin{remark}[Convergence]\label{rem:conv}
\revT{Both stages of Algorithm~\ref{alg:sals} are block-coordinate descent methods with exact block updates. In the continuous stage, the cost is nonincreasing and, since the relaxed problem has two blocks, every limit point of the iterates, if any, is stationary~\cite{Grippo2000}. In the discrete stage, \eqref{eq:Xml} is an exact minimization over the finite alphabet, as in ILSE~\cite{Talwar1996}, unlike the hard projection of ILSP~\cite{Talwar1996}. Keeping the incumbent in case of ties, this stage terminates after finitely many iterations at a partial minimizer of~\eqref{eq:crit}. The cost can increase only at the transition between the stages.}
\end{remark}



\subsection{\texorpdfstring{Self-Calibration of $\Br$}{Self-Calibration of Br}}\label{subsec:calib}
If $\Br$ is uncertain, the paired unfolding~\eqref{eq:paired} yields the LS update $\hat\Br=(\bC\kr\bF)^\dagger\bY_{(14)|(23)}[(\bD\kr\bS)^\T]^\dagger$, which is unique if $\rank(\bC\kr\bF)=Q$ and $\rank(\bD\kr\bS)=Z$. Since $\bGamma_{r,j}$ is diagonal, $(\bF,\Br)\mapsto(\bF\mathbf{\Lambda},\mathbf{\Lambda}^{-1}\Br)$ leaves~\eqref{eq:Ymj} unchanged for any invertible diagonal $\mathbf{\Lambda}$. The internal meta-atom gains are therefore unidentifiable. This is harmless for detection, but it prevents recovering $\bH$ from $\bF$ unless $\Ar$ is calibrated. Physical parameterizations of the perturbation (layer spacing, phase bias), or regularization toward a nominal $\Br^{(0)}$, are preferable to a free $Q\times Z$ matrix when data are scarce. \revT{The LS update above follows from the vectorized form~\eqref{eq:vecBr}. It can be inserted in Algorithm~\ref{alg:sals} after each $\bH$-update, with $\bF=\hat\bH\Ar$ and $\bS=\hat\bX^\T\bW_1^\T$, in which case the Gram matrices of Lemma~\ref{lem:gram} must be recomputed whenever $\Br$ changes.}

\subsection{Computational Complexity}\label{subsec:complexity}
Per iteration, the leading-order counts of complex multiplications of the $\bH$- and continuous $\bX_d$-updates are
\begin{align}
C_{\bH}&=c_{\Phi}+IN_rN_t(K+V)+V^3/3+N_rV^2,\label{eq:cH}\\
C_{\bX}&=c_{\Omega}+IN_rN_t(V+K_d)+N_t^3/3+N_t^2K_d,\label{eq:cX}
\end{align}
where $c_{\Phi}=N_t^2K+ZN_t^2+Z^2N_t+QZ^2+Q^2Z+VQ^2+V^2Q$ and $c_{\Omega}=N_rVQ+N_rQ^2+ZQ^2+Z^2Q+N_tZ^2+N_t^2Z$ are the costs of the Gram matrices~\eqref{eq:gramPhi} and~\eqref{eq:gramOmega}, the second terms are the cross terms of~\eqref{eq:Hupd} and~\eqref{eq:Xupd}, and the last ones are the linear solves. The discrete stage~\eqref{eq:Xml} costs $|\cA|^{N_t}N_t(IN_r+K_d)$ by enumeration. A na\"{\i}ve Gram computation would cost $IVN_tK+IKV^2$ instead of $c_{\Phi}$, and Lemma~\ref{lem:gram} removes the $IKV^2$ term. Apart from the cross-correlation terms, whose cost is proportional to the data size, the cost of SALS does not depend on the number of sounding states. For instance, the measured run time of one $\bH$-update (Python/NumPy, single thread) drops from $4.4$ to $2.0$~ms for $I=512$ and from $0.46$ to $0.20$~ms for $I=16$.

\section{Performance Bounds and Code Design}\label{sec:crb}
\subsection{Deterministic Semi-Blind CRB}
Treat $\boldsymbol{\theta}=[\vect(\bH)^\T,\vect(\bX_d)^\T]^\T\in\CC^{N_rV+N_tK_d}$ as deterministic unknowns. The noiseless observation $\boldsymbol{\mu}=[\vect(\bH\bP_1\bX)^\T,\ldots,\vect(\bH\bP_I\bX)^\T]^\T$ is holomorphic in $\boldsymbol{\theta}$ and the noise is circular, so the complex Fisher information matrix (FIM) is $\mathbf{J}_{\boldsymbol\theta}=\sigma^{-2}\boldsymbol{\Psi}^\H\boldsymbol{\Psi}$~\cite{deCarvalho1997}, where the Jacobian $\boldsymbol{\Psi}$ stacks, for $i=1,\ldots,I$, the row blocks
\begin{equation}\label{eq:jac}
\boldsymbol{\Psi}_i=\big[\,(\bP_i\bX)^\T\otimes\bI_{N_r}\ \ \ \boldsymbol{\Pi}_d(\bI_{K_d}\otimes\bH\bP_i)\,\big],
\end{equation}
and $\boldsymbol{\Pi}_d=[\mathbf{0}_{K_dN_r\times K_pN_r},\ \bI_{K_dN_r}]^\T$ places the data columns. By Theorem~\ref{thm:sb}, $\mathbf{J}_{\boldsymbol\theta}$ is nonsingular when (A1)--(A3) hold and a pilot entry is nonzero. Then
\begin{equation}\label{eq:crb}
\mathbb{E}\|\hat\bH-\bH\|_\mathrm{F}^2\ge\mathrm{CRB}_{\bH}\triangleq\sigma^2\tr\big\{[(\boldsymbol{\Psi}^\H\boldsymbol{\Psi})^{-1}]_{1:N_rV,1:N_rV}\big\}.
\end{equation}
The \emph{known-data} bound, attained by LS when all $K$ symbols are known, is
\begin{equation}\label{eq:gen}
\mathrm{B}_{\rm kd}=N_r\sigma^2\tr\big\{[\bPhi(\bX)\bPhi(\bX)^\H]^{-1}\big\}.
\end{equation}
A finite-alphabet receiver can outperform~\eqref{eq:crb}, which treats $\bX_d$ as continuous. Once all its decisions are correct, it behaves as a known-data estimator, so~\eqref{eq:gen} is the relevant benchmark at medium and high SNR.

\subsection{Code Design}
By~\eqref{eq:gen} and Lemma~\ref{lem:gram}, the codes affect estimation accuracy only through $\bD^\T\bD^*$ and $\bC^\T\bC^*$. For i.i.d.\ unit-power symbols, $\mathbb{E}[\bX\bX^\H]=K\bI_{N_t}$, and replacing $\boldsymbol{\Sigma}_x$ by $K\bW_1\bW_1^\H$ in~\eqref{eq:gramPhi} gives, with $\beta=1$ without loss of generality, the design criterion
\begin{equation}\label{eq:design}
\min_{\{\psi_{m,z}\},\{\phi_{j,q}\}}\ \tr\big\{\boldsymbol{\Upsilon}(\bD,\bC)^{-1}\big\},
\end{equation}
where $\boldsymbol{\Upsilon}(\bD,\bC)$ is~\eqref{eq:gramPhi} with $\boldsymbol{\Sigma}_x=\bW_1\bW_1^\H$, $[\bD]_{m,z}=e^{\jmath\psi_{m,z}}$, and $[\bC]_{j,q}=e^{\jmath\phi_{j,q}}$. Problem~\eqref{eq:design} is smooth in the $MZ+JQ$ phases. We solve it offline, since $\Ar$, $\Br$, and $\bW_1$ are fixed by the hardware, using a best-of-200 random start followed by quasi-Newton (L-BFGS) iterations on the phases. When $M\ge Z$ and $J\ge Q$, orthogonal unit-modulus (DFT) codes are natural candidates; in the practical regime $M<Z$, $J<Q$, no orthogonal design exists, and~\eqref{eq:design} must be solved numerically. The optimized codebook replaces the seed in step~(i) of the protocol; the ST-DAL states it produces still vary from slot to slot, which preserves the scheduling role of the ST-DAL~\cite{Darsena2026STSIM}.

\section{Numerical Results}\label{sec:sim}
We adopt the ST-SIM geometry of~\cite{Darsena2026STSIM}: $f_0=28$~GHz; a $2\times2$ UPA ($N_t=4$); a $3\times3$ ST-DAL ($Z=9$); and $L=5$ layers, with $5\times5$ intermediate layers ($Q=25$) and a $5\times5$ terminal DAL ($V=25$). The element spacing is $\lambda_0/2$, the layer spacing is $s_{\rm lay}=\lambda_0/2$, and all propagation matrices follow~\eqref{eq:RS}. The fixed layers have random unit-modulus coefficients, and the switched layer is the central one ($r=3$). $\Ar$, $\Br$, and $\bW_1$ are normalized to unit average column energy, which absorbs the amplitude-controlled layer gains of~\cite{Darsena2025AP}. The receiver has $N_r=2$ antennas, and $\bH$ has i.i.d.\ $\mathcal{CN}(0,1)$ entries unless stated otherwise. The codes have i.i.d.\ uniform (seeded) phases, with $M=J=4$ ($I=16$), and the acquisition block has $K=16$ QPSK symbol vectors. The SNR is defined per received sample, $\mathrm{SNR}=\sum_i\|\bH\bP_i\bX\|_\mathrm{F}^2/(IN_rK\sigma^2)$, so that all schemes are compared at the same received SNR. The NMSE is $\mathbb{E}\|\hat\bH-\bH\|_\mathrm{F}^2/\|\bH\|_\mathrm{F}^2$, averaged over $500$ independent realizations of $(\bH,\bD,\bC,\bX,\bN)$ ($300$ for Figs.~\ref{fig:Kgeo} and~\ref{fig:codes}; $200$ for Fig.~\ref{fig:robust}; $1000$ for the SER; $2000$ for Fig.~\ref{fig:Meff}). SALS uses the pilot-only LMMSE initialization, $\tau=10^{-6}$, $T_{\rm c}=30$, and $T_{\max}=60$.

With these dimensions, Proposition~\ref{prop:rankP} requires $J\ge3$ (for $M\ge3$), \eqref{eq:count} requires $MJ\ge9$, and supervised LS~\eqref{eq:pilotcond} requires $K_p\ge2$. The benchmarks are (i)~\emph{pilot-only LS}, $K_p=4$ ($IK_p=64$ pilot periods), and \emph{pilot-only LMMSE}, $K_p=2$ ($32$ pilot periods), which uses the channel prior; (ii)~\emph{conventional S-only SIM training}~\cite{Yao2024SIMCE},~\cite[Remark~2]{Darsena2026STSIM}: all layers are reprogrammed with random phases in each of $\lceil V/N_t\rceil=7$ training blocks of $N_t$ pilots ($28$ pilot periods, the minimum for $V=25$), followed by LS; (iii)~\emph{SALS-MAP}: Algorithm~\ref{alg:sals} with the ridge term $\sigma^2\|\bH\|_\mathrm{F}^2$, i.e., the MAP $\bH$-update under the same prior used by LMMSE; and (iv)~the semi-blind CRB~\eqref{eq:crb}, the known-data bound~\eqref{eq:gen}, and ML detection with perfect CSI.

\revT{Per frame ($V=25$, $N_t=4$, $I=16$, $K=16$), conventional S-only training needs $28$ pilot periods and reprograms all layers $7$ times, and pilot-only estimation with the ST-SIM needs $IK_p\ge V$ pilot periods.} The proposed scheme uses fewer pilot periods than any supervised alternative, delivers $N_tK_d$ data symbols during acquisition, and switches only the ST-DAL, which the ST-SIM switches anyway, plus one internal layer three times.

\begin{figure}[t]
\centering
\includegraphics[width=\columnwidth]{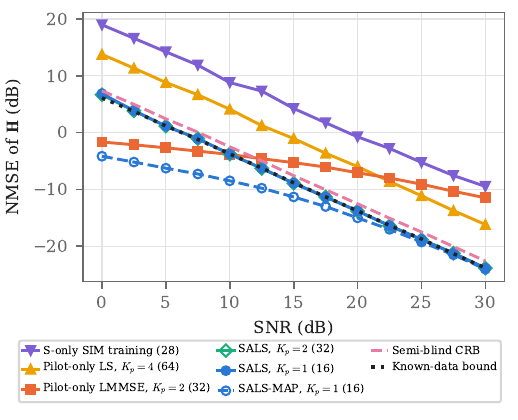}
\caption{\revT{NMSE of $\bH$ versus SNR ($N_r=2$, $M=J=4$, $K=16$); pilot periods per frame in parentheses.}}
\label{fig:nmse_snr}
\end{figure}

\subsection{Channel Estimation Accuracy}
Fig.~\ref{fig:nmse_snr} shows the NMSE of $\bH$. With a \emph{single} pilot vector per slot ($K_p=1$, i.e., $16$ pilot periods for a $25$-dimensional channel, below the supervised threshold~\eqref{eq:pilotcond}), SALS coincides with the known-data bound from about $5$~dB onward, within $0.15$~dB. Doubling the pilots ($K_p=2$) changes nothing above $5$~dB, which confirms Theorem~\ref{thm:sb}: one pilot vector suffices to fix the scalar ambiguity. At $20$~dB, SALS attains $-13.8$~dB. This is $7.8$~dB better than pilot-only LS with four times as many pilots, $6.7$~dB better than pilot-only LMMSE with twice as many pilots, and $13.1$~dB better than conventional S-only SIM training, which uses $28$ pilot periods and reprograms the whole stack seven times. SALS also lies about $1.3$~dB \emph{below} the continuous-data semi-blind CRB, since the discrete stage exploits the finite alphabet, which the CRB ignores.

At low SNR, LMMSE benefits from its prior and outperforms the prior-free SALS. Adding the same prior to SALS (SALS-MAP) closes this gap. SALS-MAP outperforms every benchmark across the full SNR range, with an NMSE of $-4.2$~dB at $0$~dB versus $-1.7$~dB for LMMSE with twice as many pilots. At high SNR, SALS-MAP and SALS coincide.

\begin{figure}[t]
\centering
\includegraphics[width=\columnwidth]{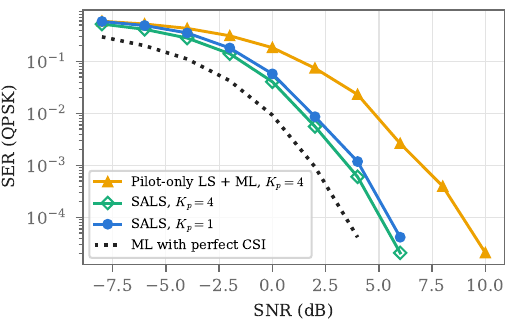}
\caption{SER of the data symbols $\bX_d$ versus SNR ($N_r=2$, $M=J=4$, $K=16$).}
\label{fig:ser}
\end{figure}

\subsection{Symbol Detection Performance}
Fig.~\ref{fig:ser} reports the SER of the data symbols $\bX_d$, with all schemes using ML detection. SALS with $K_p=1$ outperforms pilot-only LS with $K_p=4$ over the whole SNR range. At $\mathrm{SER}=10^{-2}$, it needs about $1.8$~dB versus $4.8$~dB, and at $6$~dB its SER ($4.2\times10^{-5}$) is about $60$ times lower. SALS with $K_p=4$ is slightly better at low SNR, and both SALS variants make no errors at $8$~dB. The gap to ML with perfect CSI is about $2$~dB at $\mathrm{SER}=10^{-2}$. The payload in the rest of each slot is detected with $\hat\bH$ and thus inherits the NMSE gains of Fig.~\ref{fig:nmse_snr}.

\begin{figure}[t]
\centering
\includegraphics[width=\columnwidth]{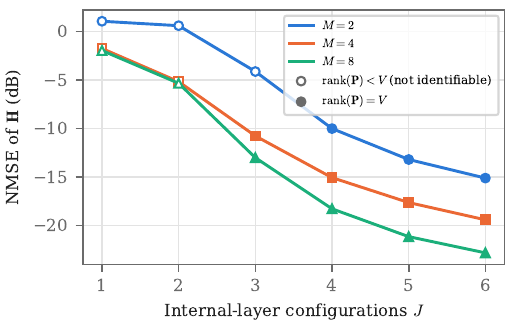}
\caption{\revT{NMSE of $\bH$ (SALS-MAP) versus $J$ at $20$~dB ($K_p=1$, $N_r=2$). Hollow markers: $\rank(\bP)<V$, i.e., $\bH$ not identifiable.}}
\label{fig:J}
\end{figure}

\subsection{Impact of the Number of Internal-Layer Configurations}
Fig.~\ref{fig:J} varies $J$ for $M\in\{2,4,8\}$ at $20$~dB. To isolate the structural effect of the sounding rank from the noise amplification caused by rank-deficient configurations in an unregularized LS update, this experiment uses SALS-MAP. In the unobservable subspace, the MAP estimate reverts to the prior mean (zero). Its NMSE in a non-identifiable configuration therefore equals the fraction of channel energy outside the observable subspace, $1-\rank(\bP)/V$, plus the error on the observable part. Hollow markers denote $\rank(\bP)<V$.

As Corollary~\ref{cor:fast} predicts, the channel is not identifiable with $J\le2$ for any $M$. For $M\in\{4,8\}$, the NMSE then equals the unobservable-energy floor: $-1.9$~dB for $J=1$ ($\rank(\bP)=9$, so $16$ of the $25$ dimensions are invisible) and $-5.5$~dB for $J=2$ ($\rank(\bP)=18$). Doubling $M$ from $4$ to $8$ does not lower this floor, since fast states cannot leave $\rng(\bG_0)$. For $M=2$, the ST-DAL excites only $MN_t=8<Z$ dimensions per internal state. With $K_p=1$, even the observable part is not semi-blind identifiable, so the NMSE stays near $0$~dB (close to the prior mean) until $J=3$. Identifiability sets in exactly where Proposition~\ref{prop:rankP} predicts: at $J=3$ for $M\in\{4,8\}$, where $3\min(9,MN_t)=27\ge25$, and at $J=4$ for $M=2$, where $J\min(9,8)\ge25$ requires $J\ge4$. Beyond the threshold, fast slots add conditioning and energy, not rank ($MN_t>Z$ for $M\ge3$): going from $M=4$ to $8$ improves the NMSE by $2.3$--$3.5$~dB, but further rank must come from the slow axis.

\begin{figure}[t]
\centering
\includegraphics[width=\columnwidth]{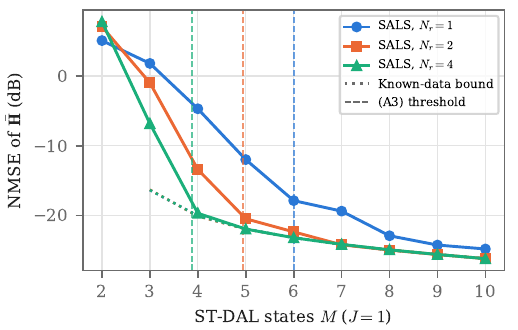}
\caption{\revT{Effective-channel regime ($J=1$): NMSE of $\bHb$ versus $M$ at $15$~dB ($K_p=1$). Vertical lines: smallest $M$ satisfying (A3) (Remark~\ref{rem:generic}).}}
\label{fig:Meff}
\end{figure}

\subsection{Effective Channel Regime}
When the S-only block is not reconfigured, the third-order model~\eqref{eq:cp3} suffices to recover $\bHb$, from which the effective channel of \emph{every} ST-DAL state, $\bHb\bDelta\bW_1$, follows. Fig.~\ref{fig:Meff} shows the NMSE of $\bHb$ versus $M$ for $N_r\in\{1,2,4\}$. Near the identifiability boundary, spurious stationary points occur occasionally, so SALS here uses the residual-checked restarts of Section~\ref{sec:rx} (at most $10$ initializations). For $M=2$, $MN_t=8<Z$, and $\bHb$ is not identifiable for any $N_r$ (NMSE above $5$~dB). The NMSE then drops sharply once $M$ reaches the smallest value satisfying (A3) \revT{(Remark~\ref{rem:generic})}, confirming Theorem~\ref{thm:sb} and the count in Corollary~\ref{cor:count}. For $N_r=4$, SALS is within $0.4$~dB of the known-data bound already at $M=4$. For $N_r=2$, it is within $1.5$~dB at $M=5$ and attains the bound from $M=7$ onward. For $N_r=1$, (A3) holds from $M=6$, but a gap of about $1.4$~dB remains up to $M=10$. With a single receive antenna, each sounding state supplies the fewest equations per unknown, so the receiver operates with a smaller margin above the algebraic threshold. Below the thresholds, the finite alphabet still helps. 

\begin{figure}[t]
\centering
\includegraphics[width=\columnwidth]{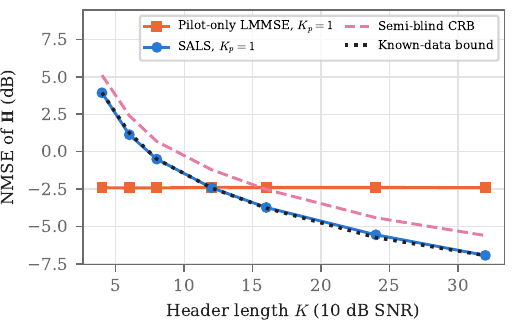}
\caption{\revT{NMSE of $\bH$ versus the block length $K$ at $10$~dB ($K_p=1$).}}
\label{fig:Kgeo}
\end{figure}

\subsection{Semi-Blind Gain and Impact of the Channel Model}
Fig.~\ref{fig:Kgeo} fixes $K_p=1$ and increases the block length $K$, i.e., the number of unknown data vectors. Pilot-only LMMSE cannot exploit them and stays at $-2.4$~dB. SALS, in contrast, tracks the known-data bound for every $K\ge8$ and improves from $3.9$~dB ($K=4$) to $-6.9$~dB ($K=32$): the unknown payload acts as additional training. This is the semi-blind gain, which no supervised scheme can provide. \revT{With a far-field geometric channel with three paths instead of i.i.d.\ Rayleigh fading, the conclusions remain the same: SALS with $K_p=1$ reaches the known-data bound from $5$~dB onward and outperforms pilot-only LS with $K_p=4$ by about $7.6$~dB.}

\begin{figure}[t]
\centering
\includegraphics[width=\columnwidth]{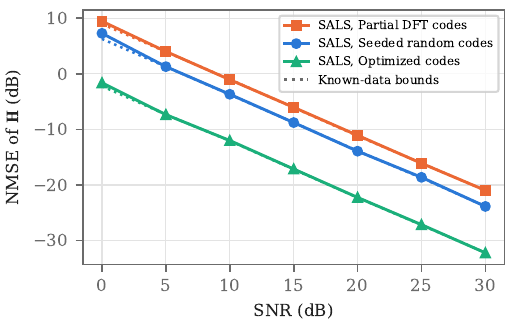}
\caption{\revT{NMSE of $\bH$ versus SNR for partial DFT, seeded random, and optimized~\eqref{eq:design} codes ($K_p=1$, $M=J=4$).}}
\label{fig:codes}
\end{figure}

\subsection{Impact of the Code Design}
Fig.~\ref{fig:codes} compares three code families. The criterion~\eqref{eq:design} takes the value $98.2$ for partial DFT codes (the first $M$ rows of the $Z$-point DFT and the first $J$ rows of the $Q$-point DFT), $53.3$ for the median random code, $32.4$ for the best of $200$ random codes, and $8.6$ after optimization. These values translate directly into NMSE: the optimized codes gain about $8.3$~dB over random codes at every SNR, whereas the structured DFT codes lose about $3$~dB. The gain does not come from increased power, since the optimized codes deliver $0.4$~dB \emph{less} average power through the stack than random ones. It comes from a better-conditioned sounding operator. Since the codes depend only on the hardware ($\Ar$, $\Br$, $\bW_1$), we compute them once and store them as a codebook.

\begin{figure}[t]
\centering
\includegraphics[width=\columnwidth]{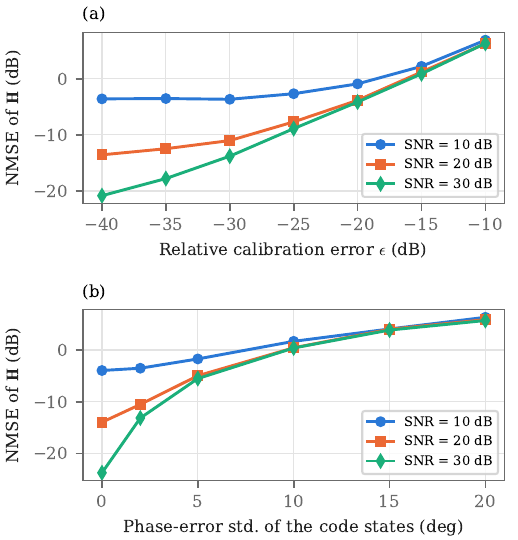}
\caption{\revT{Robustness of SALS ($K_p=1$, $M=J=4$), which uses the nominal operators, to (a)~calibration errors in $\Ar$, $\Br$, and $\bW_1$ and (b)~phase errors of the code states.}}
\label{fig:robust}
\end{figure}

\subsection{Robustness to Model Errors}
Fig.~\ref{fig:robust} evaluates mismatch between the operators assumed by the receiver and those of the hardware. In~(a), each of $\Ar$, $\Br$, and $\bW_1$ is perturbed by an independent complex Gaussian error of relative power $\epsilon$. The estimate saturates once the model error dominates the noise: a calibration error of $-40$~dB is harmless at $20$~dB SNR, $-35$~dB costs $1.3$~dB, and $-30$~dB already limits the NMSE to about $-14$~dB at $30$~dB SNR. In~(b), the programmed phases of the ST-DAL and internal layer suffer i.i.d.\ Gaussian errors. Errors below $2^\circ$ cost less than $0.5$~dB at $10$~dB SNR, but the high-SNR regime is sensitive: a $2^\circ$ error raises the NMSE at $30$~dB from $-23.7$ to $-13.1$~dB. Accurate state calibration is therefore essential at high SNR. Self-calibration (\revT{Section~\ref{subsec:calib}}) and joint estimation of slowly varying phase biases are natural extensions.

\subsection{\texorpdfstring{\revT{Convergence}}{Convergence}}
\revT{In the continuous stage of SALS, most of the cost decrease occurs within the first $5$--$10$ iterations at all SNRs. The relaxed solution also fits part of the noise, so its residual lies below the noise level. The discrete stage raises the residual by about $15\%$, to the noise level, in exchange for exact symbol decisions, which bring the channel estimate to the known-data bound in Figs.~\ref{fig:nmse_snr} and~\ref{fig:ser}, and it terminates in about two iterations, as anticipated in Remark~\ref{rem:conv}.}

\section{Conclusion}\label{sec:concl}
\revT{We have proposed a semi-blind receiver for ST-SIM transmitters, in which the fast input layer implements a wave-domain Khatri--Rao space--time code and the payload helps identify the channel. Since the ST-DAL is narrower than the radiating aperture, the fast axis alone reveals only the effective channel. Switching one internal layer among a few profiles removes this limitation and yields a fourth-order nested PARAFAC model that exposes all physical quantities. We characterized the rank of the sounding operator, proved a necessary and sufficient condition for semi-blind identifiability up to a scalar that a single pilot removes, and developed a SALS receiver whose per-iteration cost does not depend on the number of sounding states, together with the semi-blind CRB and an optimized code design. Simulations confirm that a single pilot vector per slot suffices to reach the known-data bound with fewer pilots than supervised training.} \rev{Since the physical channel is recovered, the framework applies to both space--time and conventional S-only SIM operation. In the latter case, the temporal reconfiguration of the input DAL is used only during channel acquisition, and the whole SIM is optimized and kept fixed during data transmission.} \revT{Open directions include proving the generic sufficiency of~\eqref{eq:count}, joint estimation of state-calibration errors, wideband and doubly selective extensions, which add modes to the tensor~\cite{Li2026OFDM,Li2025NF}, and validation with full-wave or multiport models~\cite{Nerini2024}.}

\appendices
\section{Proof of Lemma~\ref{lem:gram}}\label{app:gram}
For any $\mathbf{M}\in\CC^{Z\times Z}$, $[\sum_{m}\bDelta_m\mathbf{M}\bDelta_m^\H]_{z,z'}=\sum_m d_{mz}M_{zz'}d_{mz'}^*=M_{zz'}[\bD^\T\bD^*]_{z,z'}$, i.e., $\sum_m\bDelta_m\mathbf{M}\bDelta_m^\H=\mathbf{M}\had(\bD^\T\bD^*)$. Likewise, $\sum_j\bGamma_{r,j}\mathbf{M}'\bGamma_{r,j}^\H=\mathbf{M}'\had(\bC^\T\bC^*)$ for $\mathbf{M}'\in\CC^{Q\times Q}$, and $\sum_m\bDelta_m^\H\mathbf{M}\bDelta_m=\mathbf{M}\had(\bD^\H\bD)$. Then
\begin{align*}
\bPhi(\bX)\bPhi(\bX)^\H&=\sum_{j,m}\bP_{i}\bX\bX^\H\bP_{i}^\H\\
&=\sum_j\Ar\bGamma_{r,j}\Br\Big(\sum_m\bDelta_m\boldsymbol{\Sigma}_x\bDelta_m^\H\Big)\Br^\H\bGamma_{r,j}^\H\Ar^\H,
\end{align*}
and applying the two identities in turn yields~\eqref{eq:gramPhi}. Identity~\eqref{eq:gramOmega} follows in the same way from $\bOmega(\bH)^\H\bOmega(\bH)=\sum_i\bP_i^\H\bH^\H\bH\bP_i$.\hfill$\blacksquare$

\section{Proof of Proposition~\ref{prop:rankP}}\label{app:rank}
Let $\cS\triangleq\sum_{m=1}^M\rng(\bDelta_m\bW_1)\subseteq\CC^{Z}$, so $\dim\cS\le\min(Z,MN_t)$. Then $\rng(\bP)=\sum_{j=1}^J\Ar\bGamma_{r,j}\Br\cS$ is a sum of $J$ subspaces, each of dimension at most $\dim\cS$, so $\rank(\bP)\le J\min(Z,MN_t)$. Moreover, $\rng(\bP)\subseteq\rng(\Ar)$, so $\rank(\bP)\le\rank(\Ar)\le\min(V,Q)$. For $J=1$, $\rng(\bP)=\bG_0\cS$, whose dimension is at most $\min\{\rank(\bG_0),\dim\cS\}$.\hfill$\blacksquare$

\section{Proof of Theorem~\ref{thm:sb}}\label{app:thm}
\emph{Step 1 (row space).} Stack the equalities vertically: $\bOmega(\bH)\bX=\bOmega(\bH')\bX'\triangleq\tilde\bY$. By (A1)--(A2), $\rank(\tilde\bY)=N_t$ and $\rng(\tilde\bY^\T)=\rng(\bX^\T)$. Since $\tilde\bY=\bOmega(\bH')\bX'$ with $\bX'\in\CC^{N_t\times K}$, we have $\rank(\bX')\ge N_t$, so $\bX'$ has full row rank and $\rng(\bX'^\T)\supseteq\rng(\tilde\bY^\T)$. Both subspaces have dimension $N_t$, hence they coincide, and $\bX'=\mathbf{T}\bX$ for some invertible $\mathbf{T}\in\CC^{N_t\times N_t}$.

\emph{Step 2 (kernel).} Substituting and right-multiplying by $\bX^\dagger$ (note $\bX\bX^\dagger=\bI_{N_t}$) gives $\bOmega(\bH)=\bOmega(\bH')\mathbf{T}$, i.e., $\bH'\bP_i=\bH\bP_i\mathbf{T}^{-1}$ for all $i$, or $\bH'\bP=\bH\bP(\bI_I\otimes\mathbf{T}^{-1})$. Hence $(\bH',\mathbf{T}^{-1})\in\ker\cL_{\bH}$. Since $(\bH,\bI_{N_t})\in\ker\cL_{\bH}$ and $\dim\ker\cL_{\bH}=1$ by (A3), $(\bH',\mathbf{T}^{-1})=\alpha(\bH,\bI_{N_t})$, with $\alpha\ne0$ because $\mathbf{T}^{-1}$ is invertible. Thus $\bH'=\alpha\bH$ and $\bX'=\alpha^{-1}\bX$. A known entry $x_{ab}\ne0$ forces $\alpha^{-1}x_{ab}=x_{ab}$, i.e., $\alpha=1$.

\emph{Converse.} If $\dim\ker\cL_{\bH}\ge2$, pick $(\bH'',\bU'')\in\ker\cL_{\bH}$ not proportional to $(\bH,\bI)$, and let $(\bH_\epsilon,\bU_\epsilon)=(\bH,\bI)+\epsilon(\bH'',\bU'')$. For small $|\epsilon|$, $\bU_\epsilon$ is invertible and $\bH_\epsilon\bP_i\bU_\epsilon^{-1}\bX=\bH\bP_i\bX$ for all $i$. Therefore $(\bH_\epsilon,\bU_\epsilon^{-1}\bX)$ is consistent with the data, and it is not of the form $(\alpha\bH,\alpha^{-1}\bX)$, since otherwise $(\bH'',\bU'')$ would be proportional to $(\bH,\bI)$.\hfill$\blacksquare$

\emph{Proof of Corollary~\ref{cor:count}.} If $\rank(\bP)<V$, any $\bH''\ne\mathbf{0}$ with $\bH''\bP=\mathbf{0}$ gives $(\bH'',\mathbf{0})\in\ker\cL_{\bH}$, which is independent of $(\bH,\bI)$. Otherwise, $\rank(\mathbf{L}_{\bH})=N_rV+N_t^2-1$ requires at least as many rows, $IN_tN_r\ge N_rV+N_t^2-1$, which is~\eqref{eq:count}.\hfill$\blacksquare$

\end{document}